\documentclass[11pt,reqno]{amsart}
\usepackage{amsmath,amssymb,amsfonts,mathtools,mathrsfs,bm}
\usepackage[width=150mm,height=220mm,centering]{geometry}
\usepackage{array,tabularx,booktabs,longtable,enumitem}
\usepackage[noadjust]{cite}
\usepackage[hidelinks]{hyperref}
\usepackage{xcolor}
\allowdisplaybreaks[3]
\numberwithin{equation}{section}
\newtheorem{theorem}{Theorem}[section]
\newtheorem{lemma}[theorem]{Lemma}
\newtheorem{proposition}[theorem]{Proposition}
\newtheorem{corollary}[theorem]{Corollary}

\theoremstyle{definition}

\newtheorem{remark}[theorem]{Remark}
\newtheorem{hypo}{Hypothesis}
\usepackage{etoolbox}

\begin{document}
\title[Hamiltonian instability bounds and spectral stability]
{Hamiltonian instability bounds and spectral stability in the parametrically driven nonlinear Schr\"odinger equation}

\author{Xijun Hu}
\author[Huatong Shen]{Huatong Shen\textsuperscript{*}}

\makeatletter
\apptocmd{\@setauthors}{%
    \par\begingroup
    \centering\small
    School of Mathematics, Shandong University,
    Jinan 250100, P. R. China\par
    \medskip
    \textsuperscript{*}Corresponding author:
\texttt{htshen@mail.sdu.edu.cn};\par
Contributing author: \texttt{xjhu@sdu.edu.cn}.\par
    \endgroup
    \medskip
}{}{}
\makeatother


\begin{abstract}
In this paper, we investigate upper bounds for the unstable spectrum of linear Hamiltonian operators, as well as the spectral stability of stationary solutions in the parametrically driven, damped nonlinear Schr\"odinger equation. Assuming finite negative Morse index and essential positivity,
we first establish a geometric upper bound formulated in terms of the maximal dimension of negative definite isotropic subspaces. We further provide an exact variational characterization of this dimension via a self-adjoint pencil, which holds without requiring essential positivity. We also derive a computable variational upper bound, along with further refined estimates.
As an application, we obtain an explicit analytical stability region for all $1\leq\kappa<2$ and arbitrary nonnegative damping. In the undamped case, we characterize the first instability threshold over the entire parameter range, and prove that a single quartet of simple eigenvalues bifurcates off the real and imaginary axes immediately past this threshold. As $\kappa\to 2^-$, we derive the precise asymptotic behavior of this threshold and verify the asymptotic sharpness of the explicit bound. We also obtain a quadratic correction for small damping.
\end{abstract}
\maketitle

\section{Introduction}\label{sec:introduction}

In this paper, we derive upper bounds for the unstable spectrum of linear Hamiltonian operators, with applications to the spectral stability of nonlinear waves. As a concrete starting point, we consider the parametrically driven, damped nonlinear Schr\"odinger equation with nonlinearity parameter $\kappa \ge 1$, forcing amplitude $r$ and damping coefficient $\rho$:
\begin{equation}\label{eq:damped-pdnls}
i\psi_t+\psi_{xx}-\psi+2|\psi|^{2\kappa}\psi =r\overline{\psi}-i\rho\psi,
    \qquad \kappa\geq1,\quad r>\rho\geq0.
\end{equation}
For the driven, damped cubic equation, the soliton stability diagram was investigated by Barashenkov et al.~\cite{barashenkov1991stability}, while the dynamics beyond the onset of oscillatory instability were analyzed by Alexeeva et al.~\cite{alexeeva1999dynamics}. More recently, Carre\~no-Navas et al.~\cite{carreonavas2025oscillatory} extended these studies to general power-law nonlinearities and numerically mapped the stability regions in terms of the forcing amplitude and the damping coefficient. Setting $h=\sqrt{r^2-\rho^2}$ and $\theta=\arcsin(\rho/r)$, equation \eqref{eq:damped-pdnls} admits the stationary solution
$\psi_{\kappa,r,\rho}(x)=e^{-i\theta/2}\varphi_{\kappa,h}(x)$,
where
\begin{equation}\label{eq:soliton}
 \varphi_{\kappa,h}(x)
    =\left[\frac{(1+h)(\kappa+1)}{2}\right]^{\frac{1}{2\kappa}}
    \operatorname{sech}^{\frac{1}{\kappa}}
    \left(\kappa\sqrt{1+h}\,x\right).
\end{equation}
Introducing the scaled variables
\begin{equation*}
    X=\sqrt{1+h}\,x,\quad T=(1+h)t,\quad
    \varepsilon=\frac{2h}{1+h},\quad
    \delta=\frac{\rho}{1+h},
\end{equation*}
and linearizing equation \eqref{eq:damped-pdnls} around the stationary solution
$\psi_{\kappa,r,\rho}$ by considering a perturbation of the form
$e^{-i\theta/2}(f(X,T)+ig(X,T))$, we arrive at the linearized equation for $V=(f,-g)^{\mathsf T}$,
\begin{equation}
    \partial_T V=A_\delta V,\qquad
    A_\delta=
    \begin{pmatrix}
        0&-(D_\kappa-\varepsilon)\\
        C_\kappa&-2\delta I
    \end{pmatrix}.
\end{equation}

Following the approach of \cite{carreonavas2025oscillatory}, we apply the transformation $U=e^{\delta T}V$, which casts the linearized equation into Hamiltonian form
\begin{equation}\label{eq:linearized-pdnls}
\partial_T U = JL_\delta U,
\end{equation}
where the standard symplectic operator $J$ and the self-adjoint operator $L_\delta$ are given by
\begin{equation}\label{1:def-symp-L}
J = \begin{pmatrix} 0 & -I \\ I & 0 \end{pmatrix}, \qquad
L_\delta=\begin{pmatrix}
        C_\kappa&-\delta I\\
        -\delta I&D_\kappa-\varepsilon
    \end{pmatrix},
\end{equation}
and the Sturm--Liouville operators $C_\kappa$ and $D_\kappa$ take the form
\begin{equation}\label{1:CD-operators}
    \begin{aligned}
        C_\kappa &= -\partial_X^2 + 1 - (\kappa+1)(2\kappa+1)\operatorname{sech}^2(\kappa X), \\
D_\kappa &= -\partial_X^2 + 1 - (\kappa+1)\operatorname{sech}^2(\kappa X).
    \end{aligned}
\end{equation}

Since $A_\delta=JL_\delta-\delta I$, it follows that $\sigma(A_\delta)=\sigma(JL_\delta)-\delta$.
By the spectral symmetry of Hamiltonian operators, the stationary solution $\psi_{\kappa,r,\rho}$ is spectrally stable if
$\sigma(JL_\delta)\subset
\{\lambda\in\mathbb C:|\operatorname{Re}\lambda|\leq\delta\}$,
and unstable otherwise. In the absence of damping, we set $L=L_\delta|_{\delta=0}$, and the spectral stability condition reduces to $\sigma(JL)\subset i\mathbb R$. Our goal is to establish explicit analytical stability criteria for the stationary solutions on the full real line and to characterize the first instability threshold for $1\leq\kappa<2$ in the absence of damping. This motivates a general operator-theoretic problem: how to control and rule out unstable eigenvalues of a Hamiltonian operator $JL$ using the variational and geometric properties of its self-adjoint part $L$?

The relationship between variational structure and stability is a central theme in Hamiltonian evolutionary equations. The foundational work of Weinstein~\cite{weinstein1986lyapunov} and the symmetry theory of Grillakis, Shatah, and Strauss~\cite{grillakis1987stability, grillakis1990stability} established systematic variational frameworks for the orbital stability of solitary waves. On the spectral level, Jones~\cite{jones1988instability} and Grillakis~\cite{grillakis1988linearized} related the number of positive real eigenvalues of linearized Hamiltonian operators to the Morse indices of their self-adjoint components, yielding classical instability criteria for Schr\"odinger-type problems. These results demonstrate that spectral information from the self-adjoint part can force the existence of unstable modes even when the non-self-adjoint eigenvalue problem cannot be solved explicitly.

Cox et al.~\cite{cox2023hamiltonian} developed this line of thought from a symplectic geometric perspective. For scalar Schr\"odinger operators on compact intervals, they combined spatial domain rescaling with the Maslov index to establish lower bounds on the number of positive real eigenvalues. By analyzing the local behavior of eigenvalue curves near the origin, they treated non-regular crossings and linked the resulting correction terms to Jordan chains and constrained eigenvalue counts, thereby obtaining Jones--Grillakis and Vakhitov--Kolokolov criteria on compact intervals.

This paper continues our earlier work~\cite{hu2026linearized}, in which we employed the spectral flow to derive lower bounds for the number of positive real eigenvalues of a broader class of block Hamiltonian differential operators; for Sturm--Liouville systems, we unified those lower bounds via the Maslov index across bounded intervals, half-lines, and the whole line, and established an explicit formula relating the spectral flow to the index of Fredholm pairs. Here we turn to the complementary problem of bounding from above the total algebraic multiplicity $N_+(JL)$ of eigenvalues of $JL$ in the open right half-plane. Because $N_+(JL)$ accounts for both positive real eigenvalues and non-real unstable quartets, this shift from lower bounds to upper bounds is decisive for proving stability: a vanishing lower bound cannot rule out instability, nor does the absence of positive real eigenvalues preclude oscillatory instability induced by complex quartets. Conversely, showing that an upper bound on $N_+(JL)$ vanishes, together with control of the remaining essential spectrum, rigorously proves spectral stability.

The broader theoretical backdrop for such upper bounds is Hamiltonian--Krein index theory. Kapitula, Kevrekidis, and Sandstede~\cite{kapitula2004counting, kapitula2005counting} connected the count of unstable eigenvalues and purely imaginary eigenvalues with negative Krein signature to the negative Morse index of the energy or action Hessian. Chugunova and Pelinovsky~\cite{chugunova2010count} studied eigenvalue counts for generalized eigenvalue problems via Pontryagin space methods, while Kapitula and Promislow~\cite{kapitula2011stability} further clarified the role of constrained self-adjoint operators; a comprehensive account is given in the monograph~\cite{kapitula2013spectral}. In addition, Koll\'ar and Miller~\cite{kollr2014graphical} developed a graphical Krein signature theory showing how eigenvalue branches of self-adjoint pencils carry Krein information. While these theories yield exact counting identities, applying them directly to concrete differential operators often requires locating unknown purely imaginary generalized eigenspaces and computing the inertia of the restricted quadratic form on those spaces.

In a general framework for linear Hamiltonian partial differential equations, Lin and Zeng~\cite{lin2022instability} established invariant subspace decompositions, an instability index theorem, and exponential trichotomies, allowing the skew-symmetric operator $J$ to be non-invertible and unbounded and handling generalized eigenspaces embedded in the continuous spectrum. From another direction, Haragus et al.~\cite{hrgu2017counting} introduced an upper bound method based on commuting operators: by constructing an auxiliary self-adjoint operator $K$ such that $JK$ commutes with $JL$, they proved that the number of unstable eigenvalues of $JL$ is bounded by the number of nonpositive eigenvalues of $K$, and successfully applied this criterion to the transverse spectral stability of one-dimensional periodic traveling waves in the KP-II equation. Motivated by these results, we focus on the standard bounded symplectic operator $J$ with an unbounded self-adjoint $L$. We aim to derive geometric and variational upper bounds that are computable without evaluating inertia indices over nonzero purely imaginary generalized eigenspaces or seeking auxiliary commuting operators.

Our method builds on the geometry of subspaces that are simultaneously negative definite under the $L$-induced quadratic form and isotropic under the symplectic form. Guided by the canonical form theory of Hamiltonian matrices~\cite{lin1999canonical}, we construct maximal negative definite isotropic and symplectic subspaces on the relevant spectral blocks via Jordan chains, symplectic dual bases, and scaling arguments. Inspired by the work of Binding and Najman \cite{binding2000minimal} on self-adjoint pencil minimal indices, we further derive a variational characterization of this maximal dimension, based on the neutral subspace theorem of Rodman and \v{S}emrl \cite{rodman2011neutral}.

Building on these finite-dimensional results, we extend our analysis to the general operator setting via Krylov subspace reductions and a compactness argument. Theorem~\ref{thm1} establishes a geometric upper bound on the total algebraic multiplicity of unstable eigenvalues. In Theorem~\ref{thm:infinite_index}, we give a variational characterization of the maximal negative definite isotropic dimension, formulated in terms of the minimal negative Morse index of the self-adjoint pencil $L+itJ$. In particular, this variational identity remains valid even when zero lies in the essential spectrum of $L$. Corollary~\ref{cor1} provides a readily computable upper bound for the unstable spectrum, while Theorem~\ref{thm2} further sharpens these estimates by incorporating purely imaginary spectral information and negative definite invariant subspaces.

Returning to the parametrically driven equation \eqref{eq:damped-pdnls}, we first consider the case of zero damping. Combining spatial parity decomposition with a Schur complement estimate, we establish an explicit spectral stability interval $0<h\leq H_\kappa$ for all $1\leq\kappa<2$, with $H_\kappa$ given explicitly in Theorem~\ref{thm3}.  Throughout this range, we further characterize the first instability threshold $h_c(\kappa)$ in terms of the global maximum of the lowest spectral curve associated with a reduced self-adjoint pencil. The stationary soliton is spectrally stable for $0<h\leq h_c(\kappa)$; as $h$ increases slightly beyond this threshold, a single quartet of simple eigenvalues emerges in $\mathbb C\setminus(\mathbb R\cup i\mathbb R)$. Furthermore, we derive the asymptotic relation $H_\kappa\sim h_c(\kappa)\sim {(2-\kappa)^2}/{2\pi^2}$ as $\kappa\to 2^-$, demonstrating that the explicit stability bound is asymptotically sharp. Finally, by establishing a spectral relation between $JL_\delta$ and $JL$, we extend the stability interval $0<h\leq h_c(\kappa)$ to arbitrary nonnegative damping. For each fixed $\kappa\in[1,2)$, we further determine the first instability threshold for small damping and derive its quadratic correction.

The remainder of the paper is organized as follows. Section~\ref{sec:pro-results} presents the operator setting and the main results. Section~\ref{sec:finite} develops the finite dimensional Hamiltonian spectral block constructions and establishes the variational formula for matrices. Section~\ref{sec:main-result-proof} extends these results to the operator setting and proves the main abstract results. Finally, Section~\ref{sec:application} proves the spectral stability results for
equation~\eqref{eq:damped-pdnls}, including the first instability
threshold and its small-damping correction.

\section{Description of the problem and main results}\label{sec:pro-results}

The basic setup is an eigenvalue problem of the form
\begin{equation}\label{def-JL}
JLu = \lambda u,
\end{equation}
posed on a real Hilbert space $\mathcal{X} = H \oplus H$ with inner product $\langle \cdot, \cdot \rangle$, where $H$ is a real Hilbert space. Here $L : D(L) \subset X \to X$ is a densely defined self-adjoint operator, and $J : X \to X$ is the standard symplectic operator
\begin{equation}\label{def-J}
J = \begin{pmatrix} 0 & -I \\ I & 0 \end{pmatrix},
\end{equation}
where $I$ denotes the identity operator on $H$. Associated with $J$ and $L$, we define the alternating and symmetric bilinear forms
\begin{equation}\label{2:symp-form-L}
\omega(u, v) = \langle Ju, v \rangle, \qquad \mathcal{L}(u, v) = \langle Lu, v \rangle.
\end{equation}
Since $JL$ is Hamiltonian, its spectrum is symmetric with respect to both the real axis and the imaginary axis. For the instability bounds established below, we impose the following hypothesis on the self-adjoint operator $L$.
\begin{hypo}\label{hyp:main}
The operator $L$ satisfies $n^-(L) < \infty$ and $0 \notin \sigma_{\mathrm{ess}}(L)$, where $n^-(L)$ denotes the negative Morse index of $L$.
\end{hypo}
\medskip
It follows from  Hypothesis~\ref{hyp:main} that $L$ is a self-adjoint Fredholm operator that is bounded from below and has only finitely many negative eigenvalues. Hence, there exists a unique $L$-invariant orthogonal splitting
\begin{equation*}
\mathcal{X} = E^-(L) \oplus \ker(L) \oplus E^+(L),
\end{equation*}
where the subspaces $E^+(L)$ and $E^-(L)$ are defined via the Borel functional calculus by
\begin{equation*}
E^+(L) = \mathcal{R}(\chi_{\mathbb{R}^+}(L)), \quad E^-(L) = \mathcal{R}(\chi_{\mathbb{R}^-}(L)),
\end{equation*}
with $\chi_{\mathbb{R}^+}$ (respectively $\chi_{\mathbb{R}^-}$) denoting the characteristic function of $\mathbb{R}^+ = (0, +\infty)$ (respectively $\mathbb{R}^- = (-\infty, 0)$), and $\mathcal{R}(\cdot)$ denoting the range of the operator. Throughout this paper, we denote the negative Morse index of $L$ by $n^-(L) = \dim E^-(L)$ and its nullity by $n^0(L) = \dim \ker(L)$. Equivalently,
\begin{equation}\label{2:def-morse-index}
n^-(L) = \sup\left\{ \dim W \mid W \subset D(L),\; \mathcal{L}|_W < 0 \right\},
\end{equation}
where $\mathcal{L}|_W < 0$ means $\mathcal{L}(v, v) < 0$ for every $0 \neq v \in W$. More generally, for any subspace $F \subset D(L)$, the restricted negative index is given by
\begin{equation}\label{2:def-morse-index-space}
n^-(\mathcal{L}|_F) = \sup\left\{ \dim W \mid W \subset F,\; \mathcal{L}|_W < 0 \right\}.
\end{equation}

We adopt the standard convention that all real spaces and operators are implicitly complexified when discussing complex spectra, generalized eigenspaces, and the self-adjoint pencil $L + itJ$ for $t \in \mathbb{R}$.

For an isolated eigenvalue $\lambda \in \mathbb{C}$ of $JL$, its generalized eigenspace and algebraic multiplicity are
\begin{equation}\label{eq:Glambda}
G_\lambda = \bigcup_{j \ge 1} \ker(JL - \lambda I)^j, \quad m_a(\lambda) = \dim G_\lambda.
\end{equation}
Let $G_0$ denote the real generalized eigenspace of $JL$ at zero. We define the zero-block negative index $k_0 = n^-(\mathcal{L}|_{G_0})$ and the total number of unstable eigenvalues (counted with algebraic multiplicity)
\begin{equation}\label{eq:k0N}
k_0 = n^-(\mathcal{L}|_{G_0}), \quad N_+(JL) = \sum_{\operatorname{Re}\lambda > 0} m_a(\lambda).
\end{equation}
In addition, we introduce the maximal dimension $\nu(L, J)$ of finite-dimensional subspaces in $D(L)$ that are simultaneously negative definite with respect to $\mathcal{L}$ and isotropic with respect to $\omega$:
\begin{equation}\label{eq:nu}
\nu(L, J) = \sup\left\{ \dim V \mid V \subset D(L),\; \dim V < \infty,\; \mathcal{L}|_V < 0,\; \omega|_V = 0 \right\},
\end{equation}
where $\omega|_V = 0$ means $\omega(u, v) = 0$ for all $u, v \in V$.

Our first main theorem relates the unstable eigenvalue count $N_+(JL)$ to the symplectic-isotropic index $\nu(L, J)$, the negative Morse index $n^-(L)$, and the zero-block index $k_0$.

\begin{theorem}\label{thm1}
Let $JL$ be the Hamiltonian operator defined in \eqref{def-JL}, where $L$ satisfies  Hypothesis~\ref{hyp:main}. Then the total number of eigenvalues of $JL$ in the open right half-plane, counted with algebraic multiplicity, satisfies
\begin{equation}\label{eq:thm1}
N_+(JL) \le 2\nu(L, J) - n^-(L) - k_0,
\end{equation}
where $k_0$, $N_+(JL)$, and $\nu(L, J)$ are given in \eqref{eq:k0N} and \eqref{eq:nu}.
\end{theorem}

To characterize the geometric quantity $\nu(L,J)$ in Theorem~\ref{thm1}, we establish the following variational formula in terms of the self-adjoint pencil $L+itJ$. Unlike Hypothesis~\ref{hyp:main}, the following result does not require $0\notin\sigma_{\mathrm{ess}}(L)$.

\begin{theorem}\label{thm:infinite_index}
    Let $\mathcal{X}=H\oplus H$ be a real Hilbert space with the standard symplectic operator $J$ as in \eqref{def-J}, and let
$L:D(L)\subset \mathcal{X}\to \mathcal{X}$ be a densely defined
self-adjoint operator satisfying $JD(L)\subset D(L)$
and $n^-(L)<\infty$. Then
\begin{equation}
    \nu(L,J)=\min_{t\in\mathbb R}n^-(L+itJ).
\end{equation}
\end{theorem}

In fact, the inequality $\nu(L,J)\leq\min_{t\in\mathbb R}n^-(L+itJ)$
holds without the domain invariance assumption $JD(L)\subset D(L)$. Combining this inequality with Theorem~\ref{thm1} yields the following computable upper bound.

\begin{corollary}\label{cor1}
Under the assumptions of Theorem~\ref{thm1}, the number of unstable eigenvalues of $JL$ satisfies
\begin{equation}\label{eq:cor1}
N_+(JL) \le 2 \min_{t \in \mathbb{R}} n^-(L + itJ) - n^-(L) - k_0.
\end{equation}
\end{corollary}

\begin{remark}\label{rem:equi-geo-var}
Under the assumptions common to Theorems~\ref{thm1} and \ref{thm:infinite_index}, the variational upper bound is an equivalent reformulation of the geometric bound. When applying Corollary~\ref{cor1}, it suffices to find a single parameter value at which the upper bound vanishes to establish spectral stability, with no need to compute the global minimum. Furthermore, the variational identity from Theorem~\ref{thm:infinite_index} continues to hold even when zero lies in the essential spectrum of $L$.
\end{remark}

To further refine the upper bounds on $N_+(JL)$, we take into account the purely imaginary spectral structure of $JL$ and its $JL$-invariant negative definite subspaces. Let $\mathcal{I}_+$ denote the set of all isolated positive imaginary eigenvalues of finite algebraic multiplicity, namely,
\begin{equation}\label{eq:Iplus}
\mathcal{I}_+ = \left\{ \beta > 0 : i\beta \text{ is an isolated finite-multiplicity eigenvalue of } JL \right\}.
\end{equation}
For any $\beta > 0$, we define the ordinary eigenspace $F_\beta = \ker(JL - i\beta I)$ and its negative inertia index $a_\beta = n^-(\mathcal{L}|_{F_\beta})$. For each $\beta \in \mathcal{I}_+$, let $G_{i\beta}$ be the corresponding generalized eigenspace defined in \eqref{eq:Glambda}, and set
\begin{equation}\label{eq:pd}
p_\beta = n^-(\mathcal{L}|_{G_{i\beta}}), \qquad d_\beta = p_\beta - a_\beta.
\end{equation}
We also denote by $2s_*$ the maximal real dimension of $JL$-invariant negative definite subspaces in $D(L)$, that is,
\begin{equation}\label{eq:sstar}
2s_* = \max\left\{ \dim V \mid V \subset D(L),\; JL(V) \subset V,\; \mathcal{L}|_V < 0 \right\}.
\end{equation}
Moreover, for any $2l$-dimensional $JL$-invariant subspace $W \subset D(L)$ satisfying $\mathcal{L}|_W < 0$, we define its symplectic orthogonal complement by
\begin{equation}\label{eq:Wperp}
\mathcal{X}_1 = W^{\perp_J} := \left\{ u \in \mathcal{X} \mid \omega(u, w) = 0,\; \forall w \in W \right\},
\end{equation}
and set $D_1 = D(L) \cap \mathcal{X}_1$. For $t \in \mathbb{R}$, let $q_t(u, v) = \mathcal{L}(u, v) + it\omega(u, v)$ be the quadratic form associated with the pencil $L + itJ$, and denote by $q_{1,t} = q_t|_{D_1}$ its restriction to $D_1$, with negative inertia index $n^-(q_{1,t})$.

With these notations, we establish the following refined instability estimates.

\begin{theorem}\label{thm2}
Let $JL$ be the Hamiltonian operator defined in \eqref{def-JL}, where $L$ satisfies Hypothesis~\ref{hyp:main}.
\begin{enumerate}[label=(\roman*), ref=(\roman*)]
    \item \label{thm2-i} In terms of the purely imaginary spectral invariants \eqref{eq:Iplus}--\eqref{eq:sstar}, the number of unstable eigenvalues of $JL$ satisfies
    \begin{equation}\label{eq:thm2a}
    N_+(JL) \le n^-(L) - k_0 - 2s_* - 2 \sum_{\beta \in \mathcal{I}_+} d_\beta.
    \end{equation}
    \item \label{thm2-ii} For any $2l$-dimensional $JL$-invariant subspace $W \subset D(L)$ satisfying $\mathcal{L}|_W < 0$, the reduced quadratic form $q_{1,t}$ defined via \eqref{eq:Wperp} satisfies
    \begin{equation}\label{eq:thm2b}
    N_+(JL) \le 2\min_{t \in \mathbb{R}} n^-(q_{1,t}) + 2l - n^-(L) - k_0 
    \end{equation}
\end{enumerate}
\end{theorem}

\begin{remark}\label{rem:refined-bounds}
The two estimates in Theorem~\ref{thm2} exploit different spectral information. The first accounts for the additional negative inertia on purely imaginary generalized eigenspaces, while the second refines Corollary~\ref{cor1} by using any known $JL$-invariant negative definite subspace, which need not be maximal.
\end{remark}

We now apply the abstract framework developed above to equation \eqref{eq:damped-pdnls}, starting with the case $\rho=0$. The corresponding linearized Hamiltonian operator is $JL$, with $J$ and $L$ given in \eqref{1:def-symp-L}--\eqref{1:CD-operators} and parameters satisfying $\kappa \ge 1$ and $\varepsilon = 2h/(1+h) \in (0,2)$ for $h > 0$.
As established in Section~\ref{sec:application} and Lemmas~\ref{lem:DK-CK}--\ref{lem:Lo-Le-ess}, for any $0 < \varepsilon < 1$, or equivalently $0 < h < 1$, we have $0 \notin \sigma_{\mathrm{ess}}(L)$ and $n^-(L) < \infty$. Thus $L$ satisfies Hypothesis~\ref{hyp:main}.

We work on the real Hilbert space $\mathcal{X} = L^2(\mathbb{R}) \oplus L^2(\mathbb{R})$. By spatial parity symmetry, $L^2(\mathbb{R})$ admits the orthogonal decomposition $L^2(\mathbb{R}) = L^2_e(\mathbb{R}) \oplus L^2_o(\mathbb{R})$ into even and odd function subspaces. Correspondingly, the phase space splits as $\mathcal{X} = H_e \oplus H_o$, where
\begin{align*}
    H_e &= \{(f,g) \in \mathcal{X} \mid f(x)=f(-x),\ g(x)=g(-x)\}, \\
H_o &= \{(f,g) \in \mathcal{X} \mid f(x)=-f(-x),\ g(x)=-g(-x)\}.
\end{align*}
The operator $JL$ is reduced by this decomposition, with $JL = JL_e \oplus JL_o$ and $L_e = L|_{H_e}$, $L_o = L|_{H_o}$. It follows that
\begin{equation}\label{eq:parity-Nplus}
N_+(JL) = N_+(JL_e) + N_+(JL_o).
\end{equation}

For $0<\varepsilon<1$, Lemma \ref{lem:Lo-Le-ess} reduces the spectral stability problem to the even subspace $\mathcal H_e$. On this subspace, we denote the restrictions of the component operators by
\begin{equation*}
C_e = C_\kappa|_{L^2_e(\mathbb{R})}, \quad D_e = D_\kappa|_{L^2_e(\mathbb{R})}.
\end{equation*}
For $1 \le \kappa < 2$, we introduce the analytical constants
\begin{equation}\label{2:def-alpha-beta}
\alpha_\kappa = \frac{2-\kappa}{4\kappa}, \quad
\beta_\kappa = \frac{\psi_1(1/\kappa)}{32\kappa^2}, \quad
m_\kappa = \left(\sqrt{\alpha_\kappa+\beta_\kappa} - \sqrt{\beta_\kappa}\right)^{\!2}, \quad
H_\kappa = \frac{m_\kappa}{2+m_\kappa},
\end{equation}
where $\psi_1$ denotes the trigamma function $\psi_1(s) = \sum_{n=0}^\infty (n+s)^{-2}$ for $s>0$. Applying Corollary~\ref{cor1} to $\mathcal H_e$ yields the following explicit sufficient condition for spectral stability.
\begin{theorem}\label{thm3}
    For any $1 \le \kappa < 2$, let $H_\kappa$ be given by \eqref{2:def-alpha-beta}. If $0 < h \le H_\kappa$, then the stationary soliton $\varphi_{\kappa,h}$ is spectrally stable, i.e., $\sigma(JL) \subset i\mathbb{R}$.
\end{theorem}

This result yields an explicit sufficient condition for spectral stability. To determine the first instability threshold for $1\leq\kappa<2$, we introduce the lowest spectral curve on $L_e^2(\mathbb R)$ defined by
\begin{equation}\label{2:global-max}
\mu_\kappa(z) := \inf \sigma(D_e - z C_e^{-1}), \qquad 0 \le z < 1,
\end{equation}
whose global maximum characterizes the first instability threshold.

\begin{theorem}\label{thm4}
For every $\kappa\in[1,2)$, the function $\mu_\kappa$ attains a unique global maximum on $(0,1)$ at some point $z_c(\kappa)\in(0,1)$. Setting $\varepsilon_c(\kappa):=\mu_\kappa(z_c(\kappa))\in(0,1)$ and $h_c(\kappa):=\varepsilon_c(\kappa)/(2-\varepsilon_c(\kappa))$, the following statements hold:
\begin{enumerate}[label=(\roman*), ref=(\roman*)]
    \item \label{thm4-i} If $0 < h \le h_c(\kappa)$, then $\varphi_{\kappa,h}$ is spectrally stable, i.e., $\sigma(JL) \subset i\mathbb{R}$.
    \item \label{thm4-ii} There exists $\delta_\kappa>0$ such that, for
$h_c(\kappa)<h<h_c(\kappa)+\delta_\kappa$, $\varphi_{\kappa,h}$ is spectrally unstable with a single quartet of simple eigenvalues in $\mathbb C\setminus(\mathbb R\cup i\mathbb R)$.
    \item \label{thm4-iii} The explicit stability bound $H_\kappa$ from Theorem~\ref{thm3} is asymptotically equivalent to the true critical threshold as $\kappa \to 2^-$; more precisely,
    \begin{equation}
    \lim_{\kappa \to 2^-} \frac{H_\kappa}{(2 - \kappa)^2} = \lim_{\kappa \to 2^-} \frac{h_c(\kappa)}{(2 - \kappa)^2} = \frac{1}{2\pi^2},
    \end{equation}
    and in particular $\lim_{\kappa \to 2^-} H_\kappa / h_c(\kappa) = 1$.
\end{enumerate}
\end{theorem}

\begin{remark}\label{rem:stability-thresholds}
For the undamped case $\rho=0$, the explicit bounds from Theorem~\ref{thm3} yield $H_{3/2}\approx0.01091$ and $H_{7/4}\approx0.002806$, while the corresponding numerical thresholds reported in \cite{carreonavas2025oscillatory} are $0.013$ and $0.0026$, respectively.
In particular, for $\kappa=7/4$ our analytical stability interval extends beyond the numerical threshold given in that reference.
In fact, as shown in the proof of Theorem~\ref{thm4}, $H_\kappa < h_c(\kappa)$ for all $1\leq\kappa<2$, but this bound is asymptotically sharp as $\kappa\to2^-$.
\end{remark}

The stability criterion in Theorem~\ref{thm4} can be extended to the case of nonnegative damping.

\begin{corollary}\label{cor:damped-stability}
For any $1\leq\kappa<2$ and $\rho\geq0$, let $h_c(\kappa)$ be given by Theorem~\ref{thm4}. If
\begin{equation*}
    \rho<r\leq\sqrt{\rho^2+h_c^2(\kappa)},
\end{equation*}
then the stationary solution $\psi_{\kappa,r,\rho}$ of equation \eqref{eq:damped-pdnls} is spectrally stable.
\end{corollary}

We next characterize how small damping modifies the first instability threshold from Theorem~\ref{thm4}.

\begin{corollary}\label{cor:small-damping-threshold}
With the notation of Theorem~\ref{thm4}, for each fixed $\kappa\in[1,2)$ and sufficiently small $\rho\geq0$, there exists a critical value $h_c(\kappa,\rho)$ such that the stationary solution $\psi_{\kappa,r,\rho}$ is spectrally stable for $0<h\leq h_c(\kappa,\rho)$ and spectrally unstable for $h>h_c(\kappa,\rho)$ sufficiently close to $h_c(\kappa,\rho)$. Moreover, as $\rho\to0^+$,
\begin{equation*}
    h_c(\kappa,\rho)=h_c(\kappa)-z_c(\kappa)\mu_\kappa''(z_c(\kappa))\rho^2+O_\kappa(\rho^4).
\end{equation*}
\end{corollary}

\section{Finite dimensional Hamiltonian systems}\label{sec:finite}
In this section, we study the finite-dimensional specialization of the Hamiltonian operator $JL$ introduced in Section~\ref{sec:pro-results} and establish the algebraic prototypes required for the infinite-dimensional analysis in Section~\ref{sec:main-result-proof}. The section has two principal objectives: first, we decompose the phase space into complete real spectral blocks and construct maximal negative definite subspaces that are symplectic on the purely imaginary blocks and totally isotropic on the remaining blocks; second, we derive the variational characterization of $\nu(L, J)$ in terms of the Hermitian matrix pencil $L + itJ$.

\subsection{Negative definite subspaces on spectral blocks}

Taking $H = \mathbb{R}^n$ in Section~\ref{sec:pro-results}, we work on $\mathcal{X} = \mathbb{R}^{2n}$ with a real symmetric matrix $L = L^T \in \mathbb{R}^{2n \times 2n}$ and the standard symplectic matrix
\begin{equation}
J = \begin{pmatrix} 0 & -I_n \\ I_n & 0 \end{pmatrix}.
\end{equation}
All bilinear forms and spectral indices defined in Section~\ref{sec:pro-results} retain their meanings in this finite-dimensional setting, where  Hypothesis~\ref{hyp:main} holds automatically. In terms of the generalized eigenspaces $G_\lambda$ of $JL$ from Section~\ref{sec:pro-results}, the four types of complete real spectral blocks are denoted respectively by
\begin{align}\label{3:def-0,complex}
    E_0^r = G_0 \cap \mathbb{R}^{2n},\quad
    E_\lambda^r = (G_\lambda \oplus G_{-\lambda} \oplus G_{\bar{\lambda}} \oplus G_{-\bar{\lambda}}) \cap \mathbb{R}^{2n}
\end{align}
and 
\begin{align}\label{3:def-real,imaginary}
     E_a^r = (G_a \oplus G_{-a}) \cap \mathbb{R}^{2n}, \quad E_{i\beta}^{r} = (G_{i\beta} \oplus G_{-i\beta}) \cap \mathbb{R}^{2n}, 
\end{align}
where $a > 0$ and $\beta > 0$. For the cases that are neither real nor purely imaginary, we choose the representative value $\lambda = a + ib$ (with $a, b > 0$).

We first establish the orthogonality between generalized eigenspaces with respect to both $\omega$ and $\mathcal{L}$, which decouples the distinct real spectral blocks.

\begin{lemma}\label{3:lemma-orth}
    If $u\in {G}_{\lambda }$, $v\in {G}_{\mu }$ and $\lambda + \bar{\mu} \neq 0$, then $\omega(u,v)=\mathcal{L}(u,v)=0$.
\end{lemma}
\begin{proof}
    It readily follows from \eqref{2:symp-form-L} that $JL$ is skew-adjoint with respect to the sesquilinear form $\omega$. This directly implies that for any integer $k \ge 1$, 
\begin{equation*}
    \omega((JL - \lambda I)^k u, v) = (-1)^k \omega(u, (JL + \bar{\lambda} I)^k v).
\end{equation*}
For $u \in G_\lambda$ and $v \in G_\mu$, we can choose $k$ large enough such that $(JL - \lambda I)^k u = 0$, which yields $\omega(u, (JL + \bar{\lambda} I)^k v) = 0$. Because $\lambda + \bar{\mu} \neq 0$, the operator $JL + \bar{\lambda} I$ is invertible on the $JL$-invariant subspace $G_\mu$. Therefore, it maps $G_\mu$ bijectively onto itself, forcing $\omega(u, v) = 0$.

Consequently, since $JLv \in G_\mu$, we immediately obtain $\mathcal{L}(u, v) = \omega(u, JLv) = 0$.
\end{proof}
To analyze the structure of $E_{i\beta}^r$, we first focus on the complex generalized eigenspace $G_{i\beta}$. We define a form on $G_{i\beta}$ by $h(u,v) = i\omega(u,v)$. Since $\omega(u,v)$ is a skew-Hermitian sesquilinear form, $h$ is a well-defined Hermitian form on $G_{i\beta}$. Let $N=JL- i\beta I$ be the nilpotent part of the operator on $G_{i\beta}$. 

From $\omega(JLu, v) + \omega(u, JLv) = 0$, we immediately have $h(Nu, v) = -h(u, Nv)$.

\begin{lemma} \label{lem:cyclic_decomp}
There exists an $N$-invariant, $h$-orthogonal decomposition $G_{i\beta} = \bigoplus_{k=1}^m W_k$, where each $W_k = \text{span}\{e_{k,1}, \dots, e_{k,d_k}\}$ is a cyclic subspace satisfying $N e_{k,j} = e_{k, j-1}$ (with $e_{k,0} = 0$). Furthermore, $h(e_{k,j},e_{k,l})=0$ whenever $j+l<d_k+1$, and $h(e_{k,j},e_{k,l})\neq0$ whenever $j+l=d_k+1$.
\end{lemma}
\begin{proof}
We construct the decomposition by induction. Let $W = \text{span}\{g, Ng, \dots, N^{d-1}g\}$ be a cyclic subspace generated by an element $g \in G_{i\beta}$ of maximal nilpotency index $d$. By the skew-adjointness of $N$, we have:
\begin{equation*}
    h(N^{j-1}g, N^{l-1}g) = (-1)^{l-1} h(N^{j+l-2}g, g).
\end{equation*}
This implies $h(N^{j-1}g, N^{l-1}g) = 0$ whenever $j + l - 2 \ge d$ (since $N^d g = 0$). For the anti-diagonal where $j + l = d + 1$, the term is $\pm h(N^{d-1}g, g)$. 

Since $N^{d-1}\neq 0$ and $h$ is non-degenerate on $G_{i\beta}$, the Hermitian form $h((iN)^{d-1}\cdot,\cdot)$ is nonzero. By polarization, we can choose $g$ such that $h(N^{d-1}g,g)\neq 0$. This non-zero anti-diagonal ensures that the restriction $h|_W$ is non-degenerate. Consequently, we can form the $h$-orthogonal direct sum $G_{i\beta} = W \oplus W^{\perp_h}$, where
\begin{equation*}
  W^{\perp_h} = \{ v \in G_{i\beta} \mid h(w, v) = 0 \text{ for all } w \in W \}  
\end{equation*}
is the $h$-orthogonal complement of $W$.  Repeating this process on $W^{\perp_h}$ yields the desired full orthogonal decomposition $G_{i\beta} = \bigoplus_{k=1}^m W_k$.
\end{proof}

Using the $N$-invariant decomposition in Lemma~\ref{lem:cyclic_decomp}, we next relate the inertia of $\mathcal{L}$ and $h$ to construct a complex subspace of $G_{i\beta}$ on which $\mathcal{L}$ is negative definite and $h$ is positive definite.

\begin{lemma} \label{lem:scaling_subspace}
There exists a complex subspace $Z \subset G_{i\beta}$ of dimension $\frac{1}{2} n^-(\mathcal{L}|_{E_{i\beta}^r})$ such that $\mathcal{L}|_Z < 0$ and $h|_Z > 0$.
\end{lemma}
\begin{proof}
First, we establish the relationship between the inertia of $\mathcal{L}$ and $h$. Using $L=-J\cdot JL$ and $JL=i\beta I+N$ on $G_{i\beta}$, we have
\begin{equation*}
     \mathcal{L}(u,v) =-\beta h(u,v)+ih(Nu,v).
\end{equation*}
Since $N$ is nilpotent and $\beta>0$, the operator $-\beta I+i\varepsilon N$ is invertible for every $\varepsilon\in[0,1]$. Thus, by continuously scaling
the nilpotent part $N\to\varepsilon N$, the non-degeneracy and inertia of the corresponding Hermitian form are preserved. Consequently,
\begin{equation*}
     n^-(\mathcal{L}|_{G_{i\beta}}) =n^+(h|_{G_{i\beta}}).
\end{equation*}
Let $n^-(\mathcal{L}|_{E_{i\beta}^r})=2p$. By Lemma~\ref{3:lemma-orth} and the realification of $G_{i\beta}\oplus G_{-i\beta}$, we obtain
\begin{equation*}
     n^+(h|_{G_{i\beta}}) =n^-(\mathcal{L}|_{G_{i\beta}}) =p.
\end{equation*}

On each cyclic block $W_k$, let $h_{k,0}$ be the Hermitian form obtained by retaining only the anti-diagonal entries of $h|_{W_k}$. Define a scaling operator $S_\eta$ by $S_\eta e_{k,j}=\eta^j e_{k,j}$ for $\eta>0$.
By Lemma~\ref{lem:cyclic_decomp}, we have
\begin{equation*}
    \eta^{-(d_k+1)}h(S_\eta e_{k,j},S_\eta e_{k,l})
    =\eta^{j+l-d_k-1}h(e_{k,j},e_{k,l})
    \longrightarrow h_{k,0}(e_{k,j},e_{k,l})
\end{equation*}
as $\eta\to0^+$. Hence, for $u,v\in W_k$,
\begin{equation*}
    \widehat h_{k,\eta}(u,v)
    :=\eta^{-(d_k+1)}h(S_\eta u,S_\eta v)
    \longrightarrow h_{k,0}(u,v).
\end{equation*}
Since $h_{k,0}$ is non-degenerate, the invariance of inertia under congruence and its local constancy on non-degenerate Hermitian forms yield
$n^+(h_{k,0})=n^+(h|_{W_k})$. Moreover, using $NS_\eta=\eta S_\eta N$, we obtain
\begin{equation*}
   \eta^{-(d_k+1)} \mathcal{L}(S_\eta u,S_\eta v) =-\beta\widehat h_{k,\eta}(u,v) +i\eta\widehat h_{k,\eta}(Nu,v)\rightarrow-\beta h_{k,0}(u,v).
\end{equation*}
For each $k$, choose a maximal positive definite subspace
$Z_{0,k}$ of $h_{k,0}$ and set
$Z_0=\bigoplus_{k=1}^m Z_{0,k}$.
By the above convergence and the compactness of the unit
sphere in each $Z_{0,k}$, for sufficiently small $\eta>0$,
we have $h|_{S_\eta Z_{0,k}}>0$ and
$\mathcal{L}|_{S_\eta Z_{0,k}}<0$.
Since the blocks $W_k$ are mutually orthogonal with respect
to both $h$ and $\mathcal{L}$, the subspace $Z=S_\eta Z_0$
satisfies $h|_Z>0$ and $\mathcal{L}|_Z<0$, with
\begin{equation*}
        \dim_{\mathbb C}Z =\sum_{k=1}^m n^+(h_{k,0})  =\sum_{k=1}^m n^+(h|_{W_k}) =p =\frac12 n^-(\mathcal{L}|_{E_{i\beta}^r}).
\end{equation*}
This completes the proof.
\end{proof}

Taking the real part of the complex subspace $Z$ constructed in Lemma~\ref{lem:scaling_subspace} yields the desired symplectic subspace in $E_{i\beta}^r$.

\begin{proposition} \label{prop:real_negative_symplectic}
 There exists a real subspace $V \subset E_{i\beta}^r$ such that $\dim_{\mathbb{R}} V = n^-(\mathcal{L}|_{E_{i\beta}^r})$, $\mathcal{L}|_V < 0$, and $V$ is a symplectic subspace (i.e., $\omega|_V$ is non-degenerate).
\end{proposition}
\begin{proof}
Let $Z \subset G_{i\beta}$ be the $\frac{1}{2} n^-(\mathcal{L}|_{E_{i\beta}^r})$-dimensional complex subspace constructed in Lemma \ref{lem:scaling_subspace}, which satisfies $\mathcal{L}|_Z < 0$ and $h|_Z > 0$. We define the real subspace as
\begin{equation*}
    V = \{ z + \bar{z} \mid z \in Z \}.
\end{equation*}
Since $Z \subset G_{i\beta}$, $\bar{Z} \subset G_{-i\beta}$, and $G_{i\beta} \cap G_{-i\beta} = \{0\}$, the map $z \mapsto z + \bar{z}$ is a real linear isomorphism from $Z$ onto $V$. Therefore, $\dim_{\mathbb{R}} V = 2 \dim_{\mathbb{C}} Z = n^-(\mathcal{L}|_{E_{i\beta}^r})$.

For any non-zero $v = z + \bar{z} \in V$, we evaluate the quadratic form $\mathcal{L}$. Since $z \in G_{i\beta}$ and $\bar{z} \in G_{-i\beta}$, by Lemma~\ref{3:lemma-orth} and Lemma~\ref{lem:scaling_subspace} we have 
\begin{equation*}
    \mathcal{L}(v,v) = \mathcal{L}(z+\bar{z}, z+\bar{z}) = 2\mathcal{L}(z,z) < 0,
\end{equation*}
and hence $\mathcal{L}|_V < 0$.

Next, we prove that $\omega|_V$ is non-degenerate. For any non-zero $x = z + \bar{z} \in V$, we can construct $y = i(z - \bar{z}) = iz + \overline{iz} \in V$. By Lemma~\ref{3:lemma-orth}, we have
\begin{equation}\label{3:prop-eq-1}
    \omega(x,y) = \omega(z+\bar{z}, i(z-\bar{z})) = -i\omega(z,z) + i\omega(\bar{z},\bar{z}).
\end{equation}
By the definition of $h$, we have $\omega(z,z) = -ih(z,z)$. Moreover, since $J$ is real, $\omega(\bar{z},\bar{z}) = \overline{\omega(z,z)} = \overline{-ih(z,z)} = ih(z,z)$. Substituting these into \eqref{3:prop-eq-1}, we obtain
\begin{equation*}
    \omega(x,y) = -i(-ih(z,z)) + i(ih(z,z)) = -2h(z,z).
\end{equation*}
Since $z \neq 0$ and $h|_Z > 0$, we have $h(z,z) > 0$, which implies $\omega(x,y) < 0$. Therefore, for every non-zero $x \in V$, there exists a $y \in V$ such that $\omega(x,y) \neq 0$. This proves that $\omega|_V$ is non-degenerate, so $V$ is a symplectic subspace.
\end{proof}
To analyze the structure of the spectral block for an eigenvalue $\lambda = a + ib$ with $a > 0$ (covering both the complex off-axis and real non-zero cases), we utilize the non-degenerate pairing induced by $\omega$.

\begin{lemma} \label{lem:isotropic_negative_offaxis}
There exists a complex subspace $Z \subset G_\lambda \oplus G_{-\bar{\lambda}}$ such that $\dim Z=\dim G_\lambda$, $\omega|_Z = 0$, and $\mathcal{L}|_Z < 0$.
\end{lemma}
\begin{proof}
For convenience, let $d=\dim G_\lambda$. By Jordan canonical form theory, we may choose a Jordan basis $\{e_1,\ldots,e_d\}$ for $G_\lambda$ with respect to which $JL|_{G_\lambda}-\lambda I$ is strictly upper triangular, and let $\{f_1,\ldots,f_d\}$ denote the corresponding $\omega$-dual basis in $G_{-\bar\lambda}$. The nilpotent parts $N_1 = JL|_{G_\lambda} - \lambda I$ and $N_2 = JL|_{G_{-\bar{\lambda}}} + \bar{\lambda} I$ satisfy the adjoint relation
\begin{equation*}
    \omega(N_1 u, v) + \omega(u, N_2 v) = 0.
\end{equation*}
To decouple the dominant semisimple part from the nilpotent perturbation, we introduce a scaling parameter $\varepsilon > 0$. We define the scaled bases by
\begin{equation*}
    \tilde{e}_j = \varepsilon^j e_j, \quad \tilde{f}_j = \varepsilon^{-j} f_j.
\end{equation*}
The dual pairing is preserved up to scaling, since $\omega(\tilde{e}_j, \tilde{f}_k) = \varepsilon^{j-k}\omega(e_j, f_k) = \delta_{jk}$. 

We define the $d$-dimensional subspace $Z = \text{span}\{\tilde{e}_j + \tilde{f}_j\}_{j=1}^d$. For any basis vectors, the skew-Hermitian property of $\omega$ ensures complete cancellation:
\begin{equation*}
    \omega(\tilde{e}_j + \tilde{f}_j, \tilde{e}_k + \tilde{f}_k) = \omega(\tilde{e}_j, \tilde{f}_k) + \omega(\tilde{f}_j, \tilde{e}_k) = \delta_{jk} - \delta_{jk} = 0,
\end{equation*}
so that $\omega|_Z = 0$.

For the Hermitian form $\mathcal{L}(u,v) = \omega(u, JLv)$, the scaling of the basis implies that the off-diagonal entries of $N_1$ and $N_2$ contribute only $O(\varepsilon)$ terms in the modified basis. Evaluating $\mathcal L$ on the basis of $Z$ yields
\begin{align*}
    \mathcal{L}(\tilde{e}_j + \tilde{f}_j, \tilde{e}_k + \tilde{f}_k) &= \omega(\tilde{e}_j, (-\bar{\lambda}I + N_2)\tilde{f}_k) + \omega(\tilde{f}_j, (\lambda I + N_1)\tilde{e}_k) \\
    &= -\bar{\lambda}\delta_{jk} - \lambda\delta_{jk} + \omega(\tilde{e}_j, N_2\tilde{f}_k) + \omega(\tilde{f}_j, N_1\tilde{e}_k) \\
    &= -2a\delta_{jk} + O(\varepsilon).
\end{align*}
The Gram matrix of $\mathcal{L}|_Z$ therefore has $-2a$ along its main diagonal, with all nonzero off-diagonal entries bounded by $O(\varepsilon)$. By choosing $\varepsilon > 0$ sufficiently small, diagonal dominance implies that the Gram matrix is strictly negative definite, so $\mathcal{L}|_Z < 0$.
\end{proof}

\begin{proposition} \label{prop:real_negative_isotropic_offaxis}
 There exists a real subspace $V \subset E_\lambda^r$ such that $\dim_{\mathbb{R}} V = n^-(\mathcal{L}|_{E_\lambda^r})$, $\mathcal{L}|_V < 0$, and $\omega|_V = 0$. The same conclusion holds for $E_a^r$ with $a>0$.
\end{proposition}
\begin{proof}
Let $Z \subset G_\lambda \oplus G_{-\bar{\lambda}}$ denote the $d$-dimensional complex subspace constructed in Lemma \ref{lem:isotropic_negative_offaxis}. 

For $b \neq 0$, we define the real subspace $V = \{z + \bar{z} \mid z \in Z\}$. Since $Z$ and its conjugate $\bar{Z} \subset G_{\bar{\lambda}} \oplus G_{-\lambda}$ lie in disjoint invariant blocks that are orthogonal with respect to both forms, all cross terms between $Z$ and $\bar{Z}$ vanish. For any $v_i = z_i + \bar{z}_i \in V \setminus \{0\}$ with $i\in\{1,2\}$, we have
\begin{align*}
    \mathcal{L}(v_1,v_1) &= \mathcal{L}(z_1,z_1) + \mathcal{L}(\bar{z_1},\bar{z_1}) = 2\mathcal{L}(z_1,z_1) < 0, \\
    \omega(v_1,v_2) &= \omega(z_1,z_2) + \omega(\bar{z_1},\bar{z_2}) = 2\text{Re\,}\omega(z_1,z_2) = 0.
\end{align*}
The map $z \mapsto z + \bar{z}$ is an isomorphism, so $\dim_{\mathbb{R}} V = 2\dim G_\lambda=n^-(\mathcal{L}|_{E_\lambda^r})$.

For $b=0$, choose the dual bases in Lemma~\ref{lem:isotropic_negative_offaxis} to be real and set
$V=\operatorname{span}_{\mathbb R}\{\widetilde e_j+\widetilde f_j:1\le j\le d\}$. Then $\dim_{\mathbb R}V=d=n^-(\mathcal L|_{E_a^r})$, $\mathcal L|_V<0$, and $\omega|_V=0$.
\end{proof}

We next focus our attention on the root subspace of $JL$ corresponding to 0.
For convenience, we write $E_0=E_0^r$ and $N=JL|_{E_0}$ in what follows.
\begin{lemma}\label{3:oplus-decom}
There exists an $\omega$-orthogonal and $\mathcal{L}$-orthogonal direct sum decomposition:
\begin{equation}
E_0 = W_1 \oplus W_2 \oplus \dots \oplus W_r,
\end{equation}
where each $W_\alpha$ is an $N$-invariant, non-degenerate symplectic subspace that is indecomposable as an $N$-invariant symplectic subspace.
\end{lemma}

\begin{proof}
Let $k+1$ be the maximal integer such that $N^k \neq 0$ on $E_0$. If $k$ is odd, then by the non-degeneracy of $\omega|_{E_0^r}$, there exist $u,v\in E_0^r$ satisfying $\omega(N^k u, v)\neq 0$. This implies that there exists some $g$ such that $\omega(N^k g, g)\neq 0$, and we set $W_1 = \operatorname{span}\{g, Ng, \dots, N^k g\}$. If $k$ is even, there exist $x,y\in E_0^r$ with $\omega(N^k x, y)\neq 0$, and we set $W_1 = \operatorname{span}\{N^i x\}_{i=0}^k \oplus \operatorname{span}\{N^j y\}_{j=0}^k$. In both cases, $\omega|_{W_1}$ is non-degenerate, so $E_0 = W_1 \oplus W_1^\perp$. Since $\omega(N\xi,\eta) = -\omega(\xi,N\eta) = 0$ for all $\xi\in W_1^\perp$ and $\eta\in W_1$, the subspace $W_1^\perp$ is also $N$-invariant. Induction on $\dim E_0$ then completes the proof.

\end{proof}

By Lemma~\ref{3:oplus-decom}, it suffices to construct a maximal negative definite isotropic subspace on each indecomposable block $W\subset E_0$.
We treat the paired odd-length chains and the single even-length chain separately in the following two lemmas.

\begin{lemma}\label{3:lem-odd-dimensional}
Let $W\subset E_0$ be an indecomposable block consisting of two Jordan chains of length $2l+1$. There exists a subspace $V\subset W$ of dimension
$2l=n^-(\mathcal{L}|_W)$ such that $\omega|_V\equiv0$ and $\mathcal{L}|_V<0$.
\end{lemma}

\begin{proof}
By Lemma~\ref{3:oplus-decom}, there exist Jordan chain generators $x_0,y_0\in W$ satisfying $\omega(x_0,N^{2l}y_0)=1$. Set $d=2l$, $g=(g_1,g_2)=(x_0,y_0)$, and $B_j=(\omega(g_a,N^jg_b))_{a,b=1}^2$. By the skew-adjointness of $N$ with respect to $\omega$, we have $B_j^\top=(-1)^{j+1}B_j$ and
\begin{equation*}
    B_d=\begin{pmatrix}0&1\\-1&0\end{pmatrix}.
\end{equation*}
For $s=1,\ldots,d$, we iteratively modify the generators $g$ via the transformation $g+N^sgC_s$, where $C_s=-\frac12 B_d^{-1}B_{d-s}$. Since $N^{d+1}|_W=0$, this transformation preserves $B_j$ for $j>d-s$ and reduces $B_{d-s}$ to
\begin{equation*}
    B_{d-s}+(-1)^sC_s^\top B_d+B_dC_s=0.
\end{equation*}
Each transformation is the identity plus a nilpotent map on $W$, and hence preserves the Jordan chain structure. Consequently, we obtain generators $x^*,y^*$ for which $B_j=0$ for $0\leq j<d$, while $B_d$ remains unchanged.

It follows that the basis vectors $x_a=N^{2l+1-a}x^*$ and $\omega$ dual vectors $\widetilde{y}_b=(-1)^{b-1}N^{b-1}y^*$, for $1\leq a,b\leq2l+1$, satisfy
\begin{equation*}
    \omega(x_a,\widetilde{y}_b)=\delta_{a,b},\qquad
    \mathcal{L}(x_a,\widetilde{y}_b)=-\delta_{a,b+1},
    \qquad
    \omega(x_a,x_b)=\omega(\widetilde{y}_a,\widetilde{y}_b)=0.
\end{equation*}
Set $V = \operatorname{span}\{V_1, \dots, V_{2l}\}$, where
\begin{align*}
    V_i = x_{i+1} + \sum_{j=1}^{2l+1} \frac{1}{i+j-1}\widetilde{y}_j, \quad\text{where } 1 \le i \le 2l.
\end{align*}
A direct calculation gives $\omega(V_i, V_j) = 0$, so $\omega|_V \equiv 0$. Furthermore, $\mathcal{L}(V_i, V_j) = -\frac{2}{i+j-1}$. For any nonzero coefficient vector $c = (c_1, \dots, c_{2l})^T \neq 0$,
\begin{align*}
 \sum_{i,j=1}^{2l} c_i c_j \mathcal{L}(V_i, V_j) = -2 \sum_{i,j=1}^{2l} c_i c_j \int_0^1 t^{i+j-2} \, dt = -2 \int_0^1 \left(\sum_{i=1}^{2l} c_i t^{i-1}\right)^2 dt < 0,   
\end{align*}
Consequently, $\mathcal{L}|_V < 0$, $\omega|_V \equiv 0$, and $\dim V = 2l$, which completes the proof.
\end{proof}

We now consider the case of a single Jordan chain of even length.

\begin{lemma}\label{3:lem-even-dimensional}
Let $W\subset E_0$ be an indecomposable block consisting of a single Jordan chain of length $2l$. There exists an isotropic subspace $V\subset W$ of dimension $n^-(\mathcal{L}|_W)$ such that $\mathcal{L}|_V<0$.
\end{lemma}

\begin{proof}
By Lemma~\ref{3:oplus-decom}, there exists $v_0 \in W$ such that
$\omega(v_0, N^{2l-1} v_0) = -\varepsilon$, where $\varepsilon \in \{-1,1\}$.
Set $d = 2l-1$, and define $b_j(v) = \omega(v, N^j v)$ for $v \in W$ and $j \ge 0$.
By the skew-adjointness of $N$, we have $b_j(v) = 0$ whenever $j$ is even.

Proceeding as in the proof of Lemma~\ref{3:lem-odd-dimensional}, we recursively define $v_1, \dots, v_{l-1} \in W$ by
\begin{equation*}
    v_s = v_{s-1} + c_s N^{2s} v_{s-1}, \qquad
    c_s = -\frac{b_{d-2s}(v_{s-1})}{2 b_d(v_{s-1})}, \qquad s = 1, \dots, l-1.
\end{equation*}
Since $N^{d+1}|_W=0$, at each step $s$ this transformation preserves
$b_j$ for all $j>d-2s$ (in particular, $b_d(v_s)=b_d(v_0)=-\varepsilon\neq0$) and yields
\begin{equation*}
    b_{d-2s}(v_s) = b_{d-2s}(v_{s-1}) + 2c_s b_d(v_{s-1}) = 0.
\end{equation*}
Setting $v^* = v_{l-1}$, we obtain a chain generator satisfying
\begin{equation*}
    \omega(v^*, N^{2l-1} v^*) = -\varepsilon, \qquad
    \omega(v^*, N^{2m-1} v^*) = 0, \quad 1 \le m < l.
\end{equation*}

For $e_i=N^{2l-i}v^*$ ($1\leq i\leq 2l$) and normalized dual vectors
$\widetilde y_b=\varepsilon(-1)^{b-1}e_{2l+1-b}$ ($1\leq b\leq l$), we have
\begin{equation*}
    \begin{aligned}
    &\omega(e_a,\widetilde y_b)=\delta_{a,b},
    \quad
    \omega(e_a,e_b)=\omega(\widetilde y_a,\widetilde y_b)=0,\\
    &\mathcal{L}(e_a,e_b)=0,
    \quad
    \mathcal{L}(e_a,\widetilde y_b)=-\delta_{a,b+1},
    \quad
    \mathcal{L}(\widetilde y_a,\widetilde y_b)
    =\sigma\delta_{a,l}\delta_{b,l},
\end{aligned}
\end{equation*}
where $1\leq a,b\leq l$ and $\sigma:=(-1)^l\varepsilon\in\{-1,1\}$. It follows immediately that $n^-(\mathcal{L}|_W)=l-1$ if $\sigma=1$, and $n^-(\mathcal{L}|_W)=l$ if $\sigma=-1$.

If $\sigma=1$, set $V=\operatorname{span} \{V_1,\ldots,V_{l-1}\}$ with
\begin{equation*}
     V_i=e_{i+1}
    +\sum_{j=1}^{l}\frac{1}{i+j-1}\widetilde y_j,
    \quad 1\leq i\leq l-1.
\end{equation*}
Then $\omega|_V\equiv0$, and for $f(t)=\sum_{i=1}^{l-1}c_it^{i-1}\not\equiv0$, we have
\begin{equation*}
    \sum_{i,j=1}^{l-1}c_ic_j\mathcal{L}(V_i,V_j)
    =-2\int_0^1 f(t)^2\,dt
      +\left(\int_0^1 f(t)t^{l-1}\,dt\right)^2<0,
\end{equation*}
by the Cauchy--Schwarz inequality.

If $\sigma=-1$, set $V=\operatorname{span} \{V_1,\ldots,V_l\}$ with
\begin{equation*}
     V_i=\widetilde y_i
    +\sum_{j=1}^{l}\frac{1}{i+j}e_j,
    \quad 1\leq i\leq l.
\end{equation*}
Then $\omega|_V\equiv0$. For any nonzero coefficient vector $c=(c_1,\ldots,c_l)^T$, setting $g(t)=\sum_{i=1}^{l-1}c_it^i$, we obtain
\begin{equation*}
    \begin{aligned}
    \sum_{i,j=1}^{l}c_ic_j\mathcal{L}(V_i,V_j)
    &=-c_l^2-2\int_0^1g(t)^2\,dt
      -2c_l\int_0^1g(t)t^l\,dt\\
    &=-2\int_0^1
      \left(g(t)+\frac{c_l}{2}t^l\right)^2dt
-\left(1-\frac{1}{2(2l+1)}\right)c_l^2
      <0.
\end{aligned}
\end{equation*}

In both cases, the constructed vectors are linearly independent, and hence $\omega|_V\equiv0$, $\mathcal{L}|_V<0$, and $\dim V=n^-(\mathcal{L}|_W)$.
This completes the proof.
\end{proof}
Based on the above analysis, we now state our conclusion concerning maximal isotropic subspaces in the zero root subspace.
\begin{proposition}\label{prop:real-negative-isotropic-zero}
There exists a real subspace $V \subset E_0$ such that $\dim V = n^-(\mathcal{L}|_{E_0})$, $\omega|_V = 0$, and $\mathcal{L}|_V < 0$.
\end{proposition}

\begin{proof}
By Lemma~\ref{3:oplus-decom}, we decompose $E_0 = \bigoplus_{\alpha=1}^r W_\alpha$. On each component $W_\alpha$, by applying Lemma~\ref{3:lem-odd-dimensional} to paired odd-length chains and Lemma~\ref{3:lem-even-dimensional} to single even-length chains, we construct an isotropic, negative definite subspace $V_\alpha \subset W_\alpha$. Let $V = \bigoplus_{\alpha=1}^r V_\alpha$. Since the blocks are mutually orthogonal with respect to both $\omega$ and $\mathcal{L}$, we immediately have $\omega|_V = 0$ and $\mathcal{L}|_V < 0$. The dimension formula follows by summing $\dim V_\alpha = n^-(\mathcal{L}|_{W_\alpha})$ over all blocks. This completes the proof.
\end{proof}

\begin{remark} \label{rmk:maximal_symplectic}
For $\lambda\in\mathbb C\setminus(\mathbb R\cup i\mathbb R)$, the subspace $V$ constructed in Proposition~\ref{prop:real_negative_isotropic_offaxis} has even dimension. Since strict negative definiteness is an open condition and symplectic subspaces are dense in the corresponding Grassmannian, a small perturbation of $V$ yields a negative definite symplectic subspace of
$E_\lambda^r$ of dimension $n^-(\mathcal{L}|_{E_\lambda^r})$. Moreover, by replacing $L$ with $-L$, all the above geometric constructions remain valid with negative definiteness and negative inertia indices replaced by positive definiteness and positive inertia indices, respectively.
\end{remark}

\subsection{Variational characterization of the isotropic index}

We now turn to the variational characterization of $\nu(L, J)$ in terms of the Hermitian matrix pencil $L + itJ$ for $t \in \mathbb{R}$. To carry out the perturbation argument for the lower bound, we first introduce the non-positive isotropic index
\begin{equation}
\nu_{\le 0}(L, J) = \max\left\{ \dim V \mid V \subset \mathbb{R}^{2n},\; \mathcal{L}|_V \le 0,\; \omega|_V = 0 \right\}.
\end{equation}

\begin{lemma}\label{3:lemma-finite-iso-min}
  For a real symmetric matrix $L \in \mathbb{R}^{2n \times 2n}$ and the standard symplectic matrix $J$, we have
\begin{equation}
\nu_{\le 0}(L, J) = \min_{t \in \mathbb{R}} \left[ n^-(L + itJ) + n^0(L + itJ) \right].
\end{equation}
\end{lemma}
    \begin{proof}
We construct an augmented real vector space $\tilde{H} = \mathbb{R}^{2n} \oplus \mathbb{R}^{2n}$. On $\tilde{H}$, we define the augmented block matrices:
\begin{equation*}
    \tilde{L} = \begin{pmatrix} L & 0 \\ 0 & I_{2n} \end{pmatrix}, \quad \tilde{J} = \begin{pmatrix} J & 0 \\ 0 & 0 \end{pmatrix}.
\end{equation*}
Note that $\tilde{L}$ is symmetric and $\tilde{J}$ is skew-symmetric. 

Suppose $\tilde{V} \subset \tilde{H}$ is a subspace satisfying $\tilde{L}|_{\tilde{V}} = 0$ and $\tilde{J}|_{\tilde{V}} = 0$. Consider the natural projection $\pi_1: \tilde{H} \to \mathbb{R}^{2n}$ given by $\pi_1(x,y) = x$. We claim $\pi_1|_{\tilde{V}}$ is injective. Indeed, if $\pi_1(0, y) = 0$ for some $(0, y) \in \tilde{V}$, the degenerate condition yields $\langle \tilde{L}(0,y), (0,y) \rangle = \langle y, y \rangle = 0$, which forces $y = 0$. Thus, $V = \pi_1(\tilde{V})$ has the same dimension as $\tilde{V}$. 
For any $x \in V$, there exists $y$ such that $(x,y) \in \tilde{V}$. We have:
\begin{equation*}
    \langle \tilde{L}(x,y), (x,y) \rangle = \langle Lx, x \rangle + \|y\|^2 = 0 \implies \langle Lx, x \rangle = -\|y\|^2 \le 0,
\end{equation*}
and the isotropic condition gives $\tilde{J}|_{\tilde{V}} = 0 \implies J|_V = 0$. This implies
\begin{align}\label{3:lemma-max-inequality}
    \nu_{\le 0}(L,J) \geqslant  \max\big\{\dim V : V\subset \mathbb R^{4n},\ \tilde{L}|_V = 0,\ \tilde{J}|_V = 0\big\}.
\end{align}

Conversely, suppose $V \subset \mathbb{R}^{2n}$ satisfies $L|_V \le 0$ and $J|_V = 0$. Since $-L|_V$ is positive semi-definite on $V$, there exists a linear map $\phi: V \to \mathbb R^{2n}$ such that $\langle \phi x, \phi y \rangle = -\langle Lx, y \rangle$ for all $x, y \in V$. We construct the lifted subspace $\tilde{V} = \{(x, \phi x) : x \in V\} \subset \tilde{H}$. It is easy to verify that $\dim \tilde{V} = \dim V$, and for any $x, y \in V$:
\begin{align*}
    \langle \tilde{L}(x, \phi x), (y, \phi y) \rangle &= \langle Lx, y \rangle + \langle \phi x, \phi y \rangle = 0, \\
    \langle \tilde{J}(x, \phi x), (y, \phi y) \rangle &= \langle Jx, y \rangle = 0.
\end{align*}
This shows $\tilde{V}$ is completely isotropic with respect to both forms, satisfying $\tilde{L}|_{\tilde{V}} = 0$ and $\tilde{J}|_{\tilde{V}} = 0$. Hence, together with \eqref{3:lemma-max-inequality}, we have 
\begin{align}\label{3:lemma-max-equality}
    \nu_{\le 0}(L,J) =  \max\big\{\dim V : V\subset \mathbb R^{4n},\ \tilde{L}|_V = 0,\ \tilde{J}|_V = 0\big\}.
\end{align}
By a result on Hermitian pencils from \cite{rodman2011neutral}, we have
\begin{equation}\label{3:lemma-Rodman-semrl-theorem}
\begin{gathered}
\min_{(\lambda,\mu)\in \mathbb{R}^{2}} \min\left\{ n^+(\mu \tilde{L} + i\lambda \tilde{J}) + n^0(\mu \tilde{L} + i\lambda \tilde{J}),\ n^-(\mu \tilde{L} + i\lambda \tilde{J}) + n^0(\mu \tilde{L} + i\lambda \tilde{J}) \right\} \\
= \max\left\{ \dim V : V\subset \mathbb{R}^{4n},\ \tilde{L}|_V = 0,\ \tilde{J}|_V = 0 \right\}.
\end{gathered}
\end{equation}

Observing the block structure, we find that the spectrum of $\tilde{L} + it\tilde{J}$ consists precisely of the spectrum of $L + itJ$ together with the eigenvalue $1$ of multiplicity $2n$. As a consequence, the negative and zero inertias of the two pencils coincide:
\begin{equation}\label{3:lemma-morse-equality}
n^-(\tilde{L} + it\tilde{J}) = n^-(L + itJ),\quad n^0(\tilde{L} + it\tilde{J}) = n^0(L + itJ).
\end{equation}
Note that the case $\mu=0$ does not affect the minimum
in \eqref{3:lemma-Rodman-semrl-theorem}. For $\mu\neq0$, setting $t=\lambda/\mu$ and combining \eqref{3:lemma-max-equality}--\eqref{3:lemma-morse-equality} yields the desired equality.
This completes the proof.
\end{proof}

With the characterization of $\nu_{\le 0}(L, J)$ in Lemma~\ref{3:lemma-finite-iso-min} at hand, a small spectral shift yields the exact variational formula for $\nu(L, J)$.

\begin{theorem}\label{thm:finite_index}
For a real symmetric matrix $L$ and the standard symplectic matrix $J$, the maximal dimension $\nu(L, J)$ satisfies the following equality:
\begin{equation}\label{3:thm-finite-index-eq}
    \nu(L, J) = \min_{t \in \mathbb{R}} n^-(L + itJ).
\end{equation}
\end{theorem}
\begin{proof}
 Let $m = \min_{t \in \mathbb{R}} n^-(L + itJ)$. We will prove $\nu(L, J) = m$ by establishing both inequalities.

We first prove that $\nu(L, J) \le m$. Suppose $V \subset \mathbb{R}^{2n}$ is a real subspace of dimension $r$ such that $L|_V < 0$ and $J|_V = 0$. Let $V_{\mathbb{C}} = V + iV$ be its complexification, which has complex dimension $r$. For any non-zero $z = x + iy \in V_{\mathbb{C}}$, we evaluate the Hermitian form $H(t) = L + itJ$:
\begin{align*}
    \langle (L + itJ)z, z \rangle = \langle Lz, z \rangle + it \langle Jz, z \rangle = \langle Lx, x \rangle + \langle Ly, y \rangle < 0.
\end{align*}
Thus, for any $t \in \mathbb{R}$, $H(t)$ is strictly negative definite on the $r$-dimensional complex subspace $V_{\mathbb{C}}$. Consequently, $r \le n^-(L + itJ)$ for all $t$, which implies $\nu(L, J) \le m$. The assertion follows immediately if $m=0$. We may therefore assume $m\geq1$.

We next prove that $\nu(L, J) \ge m$. Let the eigenvalues of the Hermitian continuous curve $H(t) = L + itJ$ be ordered as $\lambda_1(t) \le \lambda_2(t) \le \dots \le \lambda_{2n}(t)$. Since $n^-(H(t)) \ge m$ for all $t \in \mathbb{R}$, the $m$-th eigenvalue must be strictly negative: $\lambda_m(t) < 0$.

As $|t| \to \infty$, the asymptotic behavior of the pencil is dominated by $iJ$. Specifically, $H(t)/|t| \to \pm iJ$. Since $J$ is a non-degenerate real skew-symmetric matrix, $iJ$ is a non-degenerate Hermitian matrix with exactly $n$ positive and $n$ negative eigenvalues. From classical perturbation theory, the continuous branches of eigenvalues $\lambda_m(t)$ scale linearly with $t$ at infinity, forcing $\lambda_m(t) \to -\infty$ as $|t| \to \infty$. 

Since $\lambda_m(t)$ is continuous and tends to $-\infty$ as $t \to \pm\infty$, it attains a finite global maximum over $\mathbb{R}$. In particular, there exists a constant $\gamma > 0$ such that $\lambda_m(t) \le -\gamma$ for all $t \in \mathbb{R}$.

We introduce a small positive parameter $0 < \varepsilon < \gamma$. The shifted matrix $L + \varepsilon I + itJ$ has eigenvalues $\lambda_k(t) + \varepsilon$. Therefore, $\lambda_m(t) + \varepsilon \le -\gamma + \varepsilon < 0$ for all $t$, which implies:
\begin{equation*}
    n^-(L + \varepsilon I + itJ) \ge m, \quad \forall t \in \mathbb{R}.
\end{equation*}
By the definition of $m$, there exists some $t_0 \in \mathbb{R}$ such that $n^-(L + it_0 J) = m$. By choosing $\varepsilon$ sufficiently small, we can ensure that the $m$-th eigenvalue remains negative while no zero eigenvalues shift to become negative, yielding:
\begin{equation*}
    n^-(L + \varepsilon I + it_0 J) + n^0(L + \varepsilon I + it_0 J) = m.
\end{equation*}
This establishes that
\begin{align*}
    \min_{t \in \mathbb{R}} [n^-(L + \varepsilon I + itJ) + n^0(L + \varepsilon I + itJ)] = m.
\end{align*}
Now, we apply Lemma~\ref{3:lemma-finite-iso-min} with $L + \varepsilon I$ and $J$. There exists a real subspace $V$ of dimension $m$ satisfying $(L + \varepsilon I)|_V \le 0$ and $J|_V = 0$. For any non-zero $x \in V$, we have:
\begin{equation*}
    \langle (L + \varepsilon I)x, x \rangle \le 0 \implies \langle Lx, x \rangle \le -\varepsilon \|x\|^2 < 0.
\end{equation*}
This shows that $V$ is strictly negative definite with respect to $L$ and totally isotropic with respect to $J$. Thus, $\dim V = m \implies \nu(L, J) \ge m$. Combining both bounds, we complete the proof.
\end{proof}
\section{Proofs of the main abstract results}\label{sec:main-result-proof}

In this section, we extend the finite-dimensional results of Section~\ref{sec:finite} to the operator setting and establish the abstract results of Section~\ref{sec:pro-results}. Section~\ref{sub:var-char} develops a finite-dimensional reduction for spectral blocks and proves the variational identity in Theorem~\ref{thm:infinite_index}, while Section~\ref{sub:proofs-main-bounds} establishes the instability bounds in Theorem~\ref{thm1}, Corollary~\ref{cor1}, and Theorem~\ref{thm2}.

\subsection{Finite-dimensional reduction and variational characterization}\label{sub:var-char}

We work in the setting of Section~\ref{sec:pro-results} on the real Hilbert space $\mathcal{X} = H \oplus H$. Let $E$ denote a general real spectral block of $JL$ associated with an isolated eigenvalue, namely $E_{i\beta}^r$, $E_a^r$, $E_\lambda^r$, or $E_0^r$, defined analogously to \eqref{3:def-0,complex}--\eqref{3:def-real,imaginary} with $\mathbb{R}^{2n}$ replaced by $\mathcal{X}$. By the definition of $E$, there exists a real polynomial
$P$ such that for every $x\in E$, there exists an integer $m\geq1$ satisfying $P(JL)^m x=0$.

To lift our finite-dimensional algebraic results to the infinite-dimensional space $\mathcal{X}$, we first establish the following reduction lemma, which shows that any finite-dimensional negative subspace of $E$ can be embedded into a finite-dimensional $JL$-invariant subspace.

\begin{lemma}\label{lem:invariant_embedding}
For any finite-dimensional subspace $W \subset E$ such that $L|_W < 0$, there exists a finite-dimensional, $JL$-invariant real subspace $F \subset E$ such that $W \subset F$.
\end{lemma}
\begin{proof}
Let $W = \text{span}\{w_1, \dots, w_k\}$. Since $W$ is a subspace of the generalized spectral block $E$, there exists a common integer $m \ge 1$ and a base polynomial $P(JL)$ (e.g., $P(JL) = (JL)^2 + \beta^2 I$ for $E_{i\beta}^r$, or $P(JL) = JL$ for $E_0^r$) such that $P(JL)^m w_i = 0$ for all $i = 1, \dots, k$. Let $d = \deg(P) \cdot m$. 

We construct the Krylov subspace generated by $W$ under the action of $JL$:
\begin{equation*}
    F = \sum_{j=0}^{d-1} (JL)^j W = \text{span} \{ (JL)^j w_i \mid i = 1, \dots, k; \; j = 0, \dots, d-1 \}.
\end{equation*}
Since $W$ is finite-dimensional and all operators involved are linear, $F$ is spanned by at most $k\cdot d$ vectors, which guarantees $\dim F < \infty$. As $P(JL)^m|_W = 0$, it follows immediately that $F$ is invariant under $JL$, with the inclusions $W \subset F \subset E$.
\end{proof}

Using Lemma~\ref{lem:invariant_embedding}, we extend the finite-dimensional
isotropic constructions in Propositions~\ref{prop:real_negative_isotropic_offaxis} and~\ref{prop:real-negative-isotropic-zero} to the corresponding spectral blocks of $JL$.

\begin{proposition}\label{prop:infinite_isotropic}
   Let $E$ denote the real spectral block corresponding to the zero eigenvalue ($E_0^r$), a non-zero real eigenvalue ($E_a^r$), or a complex eigenvalue that is neither real nor purely imaginary ($E_\lambda^r$). Then
\begin{equation*}
    \sup \{ \dim V \mid V \subset E, L|_V < 0, \omega|_V = 0 \} = n^-(L|_E).
\end{equation*}
In particular, if $n^-(L|_E) < \infty$, there exists a totally isotropic real subspace $V \subset E$ achieving this maximal negative definite dimension.
\end{proposition} 
\begin{proof}
Let $s = \sup \{ \dim V \mid V \subset E, L|_V < 0, \omega|_V = 0 \}$. It is trivial that $s \le n^-(L|_E)$. We prove $s \ge n^-(L|_E)$. 

Assume there exists a finite-dimensional subspace $W \subset E$ such that $L|_W < 0$. Let $\dim W = k$. 
By Lemma \ref{lem:invariant_embedding}, there exists a finite-dimensional, $JL$-invariant real subspace $F$ such that $W \subset F \subset E$.

Since the restriction $\omega|_F$ might be degenerate, we define its radical (the isotropic kernel):
\begin{equation*}
    R = \{ y \in F \mid \omega(y, x) = 0, \forall x \in F \}.
\end{equation*}
For any $y \in R$ and $x \in F$, the $JL$-invariance of $F$  implies:
\begin{equation*}
    \omega(JLy, x) = -\omega(y, JLx) = 0.
\end{equation*}
This shows $JLy \in R$, so $R$ is $JL$-invariant. 
Furthermore, for any $y \in R$ and $x \in F$, we evaluate $L$:
\begin{equation*}
    \langle Ly, x \rangle = \langle -J(JL)y, x \rangle = -\omega(JLy, x) = 0.
\end{equation*}
This yields $\langle LR, F \rangle = 0$. In particular, $L|_R = 0$.

We decompose the finite-dimensional space $F$ as $F = R \oplus Y$, where $Y$ is a complementary subspace. Since the degenerate part $R$ is factored out, the restriction $\omega|_Y$ is non-degenerate, making $(Y, \omega|_Y)$ a finite-dimensional symplectic space.

For any vector $u = r + y \in F$ (with $r \in R, y \in Y$), the cross terms vanish:
\begin{equation*}
    \langle Lu, u \rangle = \langle L(r+y), r+y \rangle = \langle Lr, r \rangle + 2\langle Lr, y \rangle + \langle Ly, y \rangle = \langle Ly, y \rangle.
\end{equation*}
This block-diagonal structure implies that the negative inertia index of $L$ on $F$ is entirely determined by its restriction to $Y$:
\begin{equation*}
    n^-(L|_F) = n^-(L|_Y).
\end{equation*}
Since $W \subset F$ and $L|_W < 0$, we have $n^-(L|_Y) = n^-(L|_F) \ge \dim W = k$.

Let $\dim Y=2d$, then $(Y, \omega|_Y)$ is symplectically isomorphic to the standard finite-dimensional symplectic space $(\mathbb{R}^{2d}, J)$. 
Let $P_Y \colon F \to Y$ denote the projection onto $Y$ corresponding to the decomposition $F = R \oplus Y$, and define
\begin{align*}
    B=P_YJL|_Y:Y\to Y.
\end{align*}
Since $R$ is $JL$-invariant, $JL|_F$ has a block upper triangular representation with respect to $F=R\oplus Y$, with $B$ as a diagonal block.
Hence $\sigma(B)\subset\sigma(JL|_F)$, and the spectrum of $B$ is contained in the set of eigenvalues defining $E$. Moreover, for any $u,v\in Y$, we have
$\mathcal{L}(u,v)=-\omega(JLu,v)=-\omega(Bu,v)$. Thus $B$ is Hamiltonian with respect to $\omega|_Y$. Choose a symplectic basis $\mathcal B=(b_1,\ldots,b_d,b_{d+1},\ldots,b_{2d})$
of $Y$, let $T:\mathbb R^{2d}\to Y$ be the corresponding coordinate isomorphism, and write
\begin{align*}
    H=\big(\langle Lb_i,b_j\rangle\big)_{i,j=1}^{2d}.
\end{align*}
Since $L$ is self-adjoint, $H$ is real symmetric. Moreover, the matrix representation $M$ of $B$ in the symplectic basis $\mathcal{B}$ satisfies $M = JH$. For all $u,v\in\mathbb R^{2d}$, we have
\begin{align*}
    \langle LTu,Tv\rangle = \langle Hu,v\rangle \quad\text{and}\quad n^-(L|_F) = n^-(H).
\end{align*}
Applying our finite-dimensional results from Proposition \ref{prop:real_negative_isotropic_offaxis} or \ref{prop:real-negative-isotropic-zero}, together with the preceding analysis, to the symplectic space $Y$, we conclude that there exists a totally isotropic subspace $V \subset Y$ such that
\begin{equation*}
    L|_V < 0, \quad \omega|_V = 0, \quad \dim V = n^-(L|_Y).
\end{equation*}
Consequently, $\dim V = n^-(L|_Y) \ge k$. Since $V \subset Y \subset F \subset E$, we have found a totally isotropic, strictly negative definite subspace of $E$ with dimension at least $k$. 

If $n^-(L|_E) = p < \infty$, we can choose $k=p$, yielding a subspace $V$ of dimension $p$. Thus $s \ge p$. 
If $n^-(L|_E) = \infty$, we can choose $W$ with arbitrarily large $k$, yielding isotropic negative definite subspaces of arbitrarily large dimensions, which implies $s = \infty$. 

In both cases, we conclude $s = n^-(L|_E)$.
\end{proof}
We now extend the finite-dimensional variational formula in Theorem~\ref{thm:finite_index} to the operator setting.

\begin{proof}[Proof of Theorem~\ref{thm:infinite_index}]
Set $m=\min_{t\in\mathbb R}n^-(L+itJ)$. Since $t=0$ is an admissible parameter, we have $m\leq n^-(L)<\infty$. Moreover, the negative indices
take values in $\mathbb N_0\cup\{\infty\}$. Hence the minimum is attained at some $t_0\in\mathbb R$.

We prove the two inequalities separately. We first prove that $\nu(L,
J) \le m$. Let $V\subset D(L)$ be a finite-dimensional subspace such that $L$ is negative definite on $V$ and $J|_{V\times V}=0$. Denote by $V_{\mathbb C}$ its complexification. Clearly, $\dim_{\mathbb C}V_{\mathbb C}=  \dim_{\mathbb R}V$.

For any $z=x+iy\in V_{\mathbb C}$, where $x,y\in V$, the isotropic condition gives $\langle Jx,y\rangle=0$. Consequently, $\langle iJz,z\rangle=0$. Thus, for every $t\in\mathbb R$,
\begin{align*}
\langle (L+itJ)z,z\rangle
=\langle Lx,x\rangle+\langle Ly,y\rangle <0,\quad z\neq0.
\end{align*}

Therefore, $L+itJ$ is negative definite on $V_{\mathbb C}$ for every $t\in\mathbb R$, and hence
\begin{align*}
    \dim V \leq  n^-(L+itJ),\qquad \forall t\in\mathbb R.
\end{align*}
Taking the supremum over all admissible subspaces $V$, we obtain
\begin{equation}\label{eq:upper-bound-v}
\nu(L,J)\leq \min_{t\in\mathbb R}n^-(L+itJ)=m.
\end{equation}
We next prove that $\nu(L,J) \ge m$. For any $s\in\mathbb R$, since $n^-(L+isJ)\geq m$, there exists an $m$-dimensional complex subspace $W_s\subset D(L_{\mathbb C})$ on which the quadratic form of $L+isJ$ is negative definite. Since $W_s$ is finite-dimensional, this strict negativity persists for all $t$ in a sufficiently small open interval $U_s$ containing $s$. Moreover, using $JD(L)\subset D(L)$, we can choose a finite-dimensional real $J$-invariant subspace
$F_s\subset D(L)$ containing the real and imaginary parts of $W_s$. Consequently,
\begin{align*}
    n^-\big((L+itJ)|_{(F_s)_{\mathbb C}}\big)
\geq m,\qquad t\in U_s.
\end{align*}
We next construct a finite-dimensional $J$-invariant subspace which provides the same lower bound for sufficiently large positive and negative values of $t$. Since the finite-dimensional case has already been established in Theorem~\ref{thm:finite_index}, we may assume that $H$ is infinite-dimensional. Choose linearly independent vectors $x_1,Jx_1,\ldots,x_m,Jx_m$ in $D(L)$, and set
\begin{align*}
    F_\infty=\operatorname{span}_{\mathbb R}
\{x_1,Jx_1,\ldots,x_m,Jx_m\}.
\end{align*}
Then $F_\infty$ is $J$-invariant. Since it is finite-dimensional, there exists $M>0$ such that $|\langle Lx,x\rangle|\leq M\|x\|^2$ for all $x\in F_\infty$.

For $1\leq j\leq m$, define $u_j^+=x_j-iJx_j$ and $u_j^-=x_j+iJx_j$.
Using $J^2=-I$, we have $iJu_j^+=-u_j^+$ and $iJu_j^-=u_j^-$. Moreover, each of the two families $\{u_j^+\}_{j=1}^m$ and $\{u_j^-\}_{j=1}^m$ is linearly independent.

It follows that, for every $u$ in the corresponding  complex spans,
\[
\begin{aligned}
\langle (L+itJ)u,u\rangle
&\leq (M-t)\|u\|^2,
&&u\in\operatorname{span}
\{u_1^+,\ldots,u_m^+\},\\
\langle (L+itJ)u,u\rangle
&\leq (M+t)\|u\|^2,
&&u\in\operatorname{span}
\{u_1^-,\ldots,u_m^-\}.
\end{aligned}
\]
Hence, for sufficiently large $T>0$,
\[
\begin{cases}
n^-\big((L+itJ)|_{(F_\infty)_{\mathbb C}}\big)
\geq m,&t>T,\\
n^-\big((L+itJ)|_{(F_\infty)_{\mathbb C}}\big)
\geq m,&t<-T.
\end{cases}
\]

Combining the local construction with the above large-parameter estimate, and using the compactness of $[-T,T]$, we can choose finitely many parameters
$t_1,\ldots,t_p\in[-T,T]$ such that
\begin{align*}
    [-T,T]\subset U_{t_1}\cup\cdots\cup U_{t_p}.
\end{align*}
Define
\begin{align*}
    F=F_\infty+F_{t_1}+\cdots+F_{t_p}.
\end{align*}
Then $F$ is finite-dimensional, $J$-invariant, and contained in $D(L)$. By construction, for every $t\in\mathbb R$, at least one of the finite-dimensional
subspaces used in the construction provides an $m$-dimensional negative subspace. Therefore,
\begin{equation*}
n^-\big((L+itJ)|_{F_{\mathbb C}}\big)
\geq m,\quad \forall t\in\mathbb R.
\end{equation*}
Since $F$ is $J$-invariant, we may choose vectors $y_1,\ldots,y_d$ such that
$\{Jy_1,\ldots,Jy_d,y_1,\ldots,y_d\}$ forms an orthonormal basis of $F$.
Let $\widehat L$ and $\widehat J$ denote the matrices of the restricted
forms $\mathcal L|_F$ and $\omega|_F$ with respect to this basis, respectively. Then $\widehat L$ is real symmetric and $\widehat J$ is the standard symplectic matrix. Applying Theorem \ref{thm:finite_index}, we find a $k$-dimensional subspace $V_0 \subset \mathbb{R}^{2d}$ with $k \ge m$ satisfying
\begin{align*}
    \widehat{L}|_{V_0} < 0, \quad \widehat{J}|_{V_0} = 0.
\end{align*}
We then set $V=(Jy_1,\ldots,Jy_d,y_1,\ldots,y_d) V_0$. A straightforward verification shows that $V$ satisfies
\begin{align*}
    L|_V < 0, \quad J|_V = 0.
\end{align*}
Since $F \subset D(L)$, we immediately obtain $\nu(L,J) \ge m$. Combining this lower bound with the upper bound from \eqref{eq:upper-bound-v}, we conclude that
\begin{align*}
    \nu(L,J) = \min_{t\in\mathbb{R}} n^-(L + itJ).
\end{align*}
This completes the proof.
\end{proof}
\begin{remark}\label{4:remark-complex-structure}
Using a real congruence transformation, Theorem~\ref{thm:finite_index} extends naturally to any invertible real skew-symmetric matrix $J$. 
Similarly, Theorem~\ref{thm:infinite_index} holds for any bounded skew-adjoint operator $J$ satisfying $J^2 = -I$, provided that $L$ is self-adjoint, $JD(L) \subset D(L)$, and $n^-(L) < \infty$.
\end{remark}

\subsection{Proofs of the instability bounds}\label{sub:proofs-main-bounds}

We now turn to the proofs of Theorem~\ref{thm1}, Corollary~\ref{cor1}, and Theorem~\ref{thm2}. To establish Theorem~\ref{thm1}, we first prepare two auxiliary lemmas: the first provides the additivity of the negative Morse index under an $\mathcal{L}$-orthogonal decomposition of $D(L)$, and the second gives a lower bound on the dimension of $J$-isotropic subspaces inside any finite-dimensional $\mathcal{L}$-negative definite subspace.

\begin{lemma}\label{lemma:L_decomposition}
Let $L$ be an unbounded self-adjoint operator with domain $D(L)$ on a Hilbert space $\mathcal{X}$, and suppose that $n^-(L) = k < \infty$. Assume there exist closed subspaces $\mathcal{X}_1, \mathcal{X}_2$ satisfying $\mathcal{X} = \mathcal{X}_1 \oplus \mathcal{X}_2$, and define $D_i = D(L) \cap \mathcal{X}_i$ for $i=1,2$. If $D(L) = D_1 \oplus D_2$ and $L(u_1,u_2)=0$ for all $u_1\in D_1$, $u_2\in D_2$, then
\begin{align*}
    n^-(L) = n^-(L|_{D_1}) + n^-(L|_{D_2}).
\end{align*}
\end{lemma}
\begin{proof}
Let $k_i = n^-(\mathcal{L}|_{D_i})$. There exist $k_i$-dimensional negative definite spaces $V_i$ in $D_i$, and $V_1 \oplus V_2$ forms an $L$-negative definite space. Thus, $n^-(L) \ge k_1 + k_2$.

Since $L|_{V_i} < 0$, we can write $D_i = V_i \oplus \tilde{D}_i$, where
\begin{align*}
    \tilde{D}_i = \{x \in D_i \mid \langle L x, y \rangle = 0, \forall y \in V_i\}.
\end{align*}
Then $L|_{\tilde{D}_i} \ge 0$. Thus, $D(L) = (V_1 \oplus V_2) \oplus (\tilde{D}_1 \oplus \tilde{D}_2)$. Let $W\subset D(L)$ be an $\mathcal{L}$-negative definite subspace, and let $P \colon D(L) \to V_1 \oplus V_2$ be the projection associated with this decomposition. If $Px = 0$, then $\langle L x, x \rangle \ge 0$. Consequently, for any $x \in W$, one has $x - Px \in \tilde{D}_1 \oplus \tilde{D}_2$. 
Therefore, $\dim W \le \dim(V_1 \oplus V_2)$, which implies $n^-(L) \le k_1 + k_2$. This completes the proof of the lemma.
\end{proof}

\begin{lemma}\label{lem-ima-iso-bound}
Let $U$ be an $r$-dimensional real subspace with $L|_U < 0$. Then there exists a real subspace $W \subset U$ such that $J|_{W\times W} = 0$, $L|_W < 0$, and $\dim W \ge \left\lceil \frac{r}{2} \right\rceil$.
\end{lemma}

\begin{proof}
If $r = 0$, the assertion holds trivially with $W = \{0\}$, so we assume $r \ge 1$. Let $W$ be a maximal-dimensional $\omega$-isotropic subspace of $U$, and set $l = \dim W$. Since every one-dimensional subspace of $U$ is $\omega$-isotropic, we have $l \ge 1$. Define 
\begin{equation*}
 {W}^{{\perp }_{J,U}} = \{u \in U \mid \langle Ju, w \rangle = 0, \forall w \in W\}.
\end{equation*} 
Since $W$ is closed and $W \subset {W}^{{\perp }_{J,U}}$, if there exists $v \in {W}^{{\perp }_{J,U}} \setminus W$, then $W + \text{span}\{v\}$ yields a contradiction to maximality. Choose a basis $w_1,\ldots,w_l$ of $W$. Consider the linear mapping $\varphi: U \to \mathbb{R}^l$ defined by
\begin{equation*}
\varphi(u) = \bigl( \langle Ju, w_1 \rangle, \dots, \langle Ju, w_l \rangle \bigr)^\top,
\end{equation*}
then $\varphi(u)  = 0 \iff \langle Ju, W \rangle = 0 \iff u \in {W}^{{\perp }_{J,U}} \cap U$.

By the rank-nullity theorem, $\dim \ker \varphi + \dim \operatorname{Im} \varphi = \dim U = r$. Combined with the identity $\ker \varphi = W$, this yields $l \ge \left\lceil \frac{r}{2} \right\rceil$, completing the proof of the lemma.
\end{proof}

With Lemmas~\ref{lemma:L_decomposition} and~\ref{lem-ima-iso-bound} established, we are ready to prove Theorem~\ref{thm1} and Corollary~\ref{cor1}.

\begin{proof}[Proof of Theorem~\ref{thm1}]
    By Hypothesis~\ref{hyp:main} and standard spectral theory for Hamiltonian operators, the spectrum of $JL$ outside the imaginary axis consists of at most finitely many isolated eigenvalues of finite algebraic multiplicity. Moreover, by Hypothesis~\ref{hyp:main} and the invertibility of $J$, the operator $JL$ is Fredholm of index zero. Since the spectrum of $JL$ outside the imaginary axis is finite, there exist resolvent points arbitrarily close to zero. By the analytic Fredholm theorem, if $0\in\sigma(JL)$, then it is an isolated eigenvalue of finite algebraic multiplicity. Hence we may choose a closed contour $\Gamma$ disjoint from the imaginary axis, such that all eigenvalues of $JL$ in the open right half-plane lie inside $\Gamma$, and all eigenvalues in the open left half-plane lie inside $-\Gamma$. We define the real subspace associated with eigenvalues inside $\Gamma \cup (-\Gamma)$ as
\begin{equation*}
    Z_u=\left(
    \bigoplus\nolimits_{\lambda\in
    \operatorname{int}\Gamma\cup\operatorname{int}(-\Gamma)}
    G_\lambda
    \right)\cap\mathcal{X},
    \qquad Z=E_0^r\oplus Z_u.
\end{equation*}
Evidently, $Z \subset D(JL) = D(L)$ and $Z$ is invariant under $JL$, i.e., $JLZ \subset Z$. Since $(JL)^*=-J(JL)J^{-1}$, the corresponding Riesz projection $P_Z$ satisfies $P_Z^*J=JP_Z$. Consequently, $\omega|_Z$ is non-degenerate, and we have the symplectic orthogonal decomposition $\mathcal{X} = Z \oplus Z^{\perp_J}$, where
\begin{equation*}
   Z^{\perp_J} = \{u \in \mathcal{X} \mid \langle Ju, z \rangle = 0 \text{ for all } z \in Z\}.
\end{equation*}
It follows immediately that $D(L) = Z \oplus \bigl(D(L) \cap Z^{\perp_J}\bigr)$. Moreover, for any $f \in Z$ and $g \in D(L) \cap Z^{\perp_J}$, we have $\langle Lf, g \rangle = 0$. Applying Lemma \ref{lemma:L_decomposition} yields
\begin{equation}\label{lem:morse-index-de}
  n^-(L) = n^-(L|_Z) + n^-\bigl(L|_{D(L) \cap Z^{\perp_J}}\bigr).
\end{equation} 
Setting $r = n^-\bigl(L|_{D(L) \cap Z^{\perp_J}}\bigr)$, it follows from Proposition \ref{prop:infinite_isotropic} and Lemma \ref{lem-ima-iso-bound} that there exists an $L$-negative definite, $J$-isotropic subspace of $\mathcal{X}$ with dimension at least $n^-(L|_Z) + \lceil r/2 \rceil$.
Together with  \eqref{lem:morse-index-de} and the definitions of $\nu(L,J)$ and $k_0$, this yields the estimate below.
\begin{align}\label{relation-restriction-index-morse-index}
\nu(L, J) &\ge n^-(L|_Z) + \lceil \frac{r}{2} \rceil \ge n^-(L|_Z)+\frac{n^-(L)-n^-(L|_Z)}{2}.
\end{align}
By Lemma~\ref{3:lemma-orth} and the inertia properties of the non-imaginary spectral blocks, we obtain
\begin{equation}\label{proof-theorem-block-index}
n^-(L|_Z) = N_+(JL) + k_0.
\end{equation}
Substituting \eqref{proof-theorem-block-index} into \eqref{relation-restriction-index-morse-index} and simplifying directly complete the proof of the theorem.
\end{proof}

\begin{proof}[Proof of Corollary~\ref{cor1}]
Note that inequality \eqref{eq:upper-bound-v} holds without the assumption $JD(L)\subset D(L)$. Combining \eqref{eq:upper-bound-v} with Theorem~~\ref{thm1} yields the desired estimate.
\end{proof}

We next prove the refined instability bounds in Theorem~\ref{thm2}.

\begin{proof}[Proof of Theorem~\ref{thm2} \ref{thm2-i}]
We begin by characterizing the maximal negative invariant subspace in terms of the eigenspace indices. Specifically, we have
\begin{equation}\label{eq:s-star-identity}
s_* = \sum_{\beta>0} a_\beta.
\end{equation}

Let $V \subset  D(L)$ be an arbitrary $JL$-invariant real subspace with $L|_V < 0$. Since $\dim V \le n^-(L) < \infty$ and
\begin{equation*}
    \langle L JL u, v \rangle + \langle L u, JL v \rangle = 0 \quad \text{for all } u,v \in V,
\end{equation*}
the restriction $JL|_V$ is skew-adjoint with respect to the positive definite inner product $-\langle L\,\cdot\,,\,\cdot\,\rangle$ on $V$. As $J$ is invertible and $L|_V < 0$, $JL|_V$ is invertible. Its complexification is thus diagonalizable, with only nonzero purely imaginary eigenvalues. Hence
\begin{equation*}
V_{\mathbb{C}} = \bigoplus_{\beta>0} \bigl(V_\beta \oplus \overline{V_\beta}\bigr), \quad V_\beta \subset F_\beta, \quad \dim V \le 2\sum_{\beta>0} a_\beta.
\end{equation*}

Conversely, for each $\beta>0$, take an $a_\beta$-dimensional negative definite complex subspace $Z_\beta \subset F_\beta$. Then $(Z_\beta \oplus \overline{Z_\beta}) \cap \mathcal{X}$ is a $2a_\beta$-dimensional $JL$-invariant real subspace on which $\mathcal L$ is negative definite. Together with Lemma~\ref{3:lemma-orth}, we complete the proof of identity \eqref{eq:s-star-identity}.

By the definitions of $p_\beta$ and $E_{i\beta}^r$, it is straightforward to see that $n^-(L|_{E_{i\beta}^r}) = 2p_\beta$. These spectral blocks are pairwise $L$-orthogonal, and thus
\begin{equation*}
2\sum_{\beta\in\mathcal{I}_+} p_\beta \le n^-(L),
\end{equation*}
with only finitely many nonzero terms in the sum. We then choose maximal $L$-negative definite real subspaces on each of the non-imaginary spectral blocks, $E_0$, the spaces $E_{i\beta}^r$ for $\beta\in\mathcal{I}_+$, and the real subspaces induced by $F_\beta$ for $\beta\notin\mathcal{I}_+$. This yields the following inequality.
\begin{equation}\label{eq:pre-estimate-p2}
N_+(JL) + k_0 + 2\sum_{\beta\in\mathcal{I}_+} p_\beta + 2\sum_{\substack{\beta>0 \\ \beta\notin\mathcal{I}_+}} a_\beta \le n^-(L).
\end{equation}
Combining \eqref{eq:s-star-identity} and \eqref{eq:pre-estimate-p2} with the relation $p_\beta = a_\beta + d_\beta$ yields Theorem~\ref{thm2} \ref{thm2-i}.
\end{proof} 

\begin{proof}[Proof of Theorem~\ref{thm2} \ref{thm2-ii}]
Since $W$ is $JL$-invariant and $\mathcal{L}|_W < 0$, the restriction $\omega|_W$ is non-degenerate. Consequently, we have the direct sum decompositions
\begin{equation*}
\mathcal{X} = W \oplus \mathcal{X}_1, \qquad D(L) = W \oplus D_1.
\end{equation*}
Moreover, $W$ and $\mathcal{X}_1$ (resp.\ $D_1$) are orthogonal with respect to both $J$ and $L$, which immediately yields $n^-(L|_{D_1}) = n^-(L) - 2l$. In addition, $\mathcal{X}_1$ is $JL$-invariant, whereas $JL|_W$ is skew-adjoint and invertible with respect to the positive definite inner product $-L|_W$; hence,
\begin{equation*}
\sigma(JL|_W) \subset i\mathbb{R} \setminus \{0\}.
\end{equation*}

Let $P \colon \mathcal{X} \to W$ denote the projection onto $W$ along $\mathcal{X}_1$, and let $P_W \colon \mathcal{X} \to W$ be the orthogonal projection onto $W$ in $\mathcal{X}$. Define the finite-rank linear map $M_W = P_W L|_W \colon W \to W$. For any $R > 0$, consider the perturbed operator
\begin{equation*}
L_R = L + P^*(R I_W - M_W)P.
\end{equation*}
Since $M_W$ is self-adjoint on $W$, the perturbation $P^*(R I_W - M_W)P$ is a bounded self-adjoint finite-rank operator. Therefore, $L_R$ remains self-adjoint with domain $D(L_R) = D(L)$, and by Weyl's theorem on the essential spectrum, $0 \notin \sigma_{\mathrm{ess}}(L_R)$. Furthermore, using the $L$-orthogonality between $W$ and $D_1$, for every $w \in W$ and $u \in D_1$ we obtain
\begin{equation}\label{eq:LR-form}
L_R(w+u, w+u) = R\|w\|^2 + \langle Lu, u \rangle.
\end{equation}
Since $R > 0$, it follows directly from \eqref{eq:LR-form} that
\begin{equation*}
n^-(L_R) = n^-(L|_{D_1}) = n^-(L) - 2l.
\end{equation*}

Since the finite-rank perturbation vanishes on $\mathcal{X}_1$, we have $JL_R|_{\mathcal{X}_1} = JL|_{\mathcal{X}_1}$. On the other hand, both $L(W)$ and $L_R(W)$ lie in $\mathcal{X}_1^\perp$. Since $\dim L(W) = \dim W = \operatorname{codim} \mathcal{X}_1$, it follows that $L_R(W) \subset \mathcal{X}_1^\perp = L(W)$, and hence 
\begin{equation*}
 JL_R(W) \subset JL(W) \subset W,
\end{equation*}
which shows that $W$ is $JL_R$-invariant. By \eqref{eq:LR-form}, $L_R|_W$ defines a positive definite inner product on $W$, with respect to which $JL_R|_W$ is skew-adjoint and invertible, so $\sigma(JL_R|_W) \subset i\mathbb{R} \setminus \{0\}$. Combining these facts with $JL_R|_{\mathcal{X}_1} = JL|_{\mathcal{X}_1}$, we deduce that
\begin{equation*}
N_+(JL_R) = N_+(JL), \qquad n^-\bigl(L_R|_{E_0(JL_R)}\bigr) = n^-\bigl(L|_{E_0(JL)}\bigr) = k_0.
\end{equation*}

Next, let $m_1 = \min_{t \in \mathbb{R}} n^-(q_{1,t})$. Since $n^-(q_{1,t})\in\mathbb N_0\cup\{\infty\}$ and $n^-(q_{1,0})<\infty$, this minimum is attained at some $t_*\in\mathbb R$, i.e., $m_1 = n^-(q_{1,t_*})$. Choose $R > |t_*|\|J\|$. For any nonzero $w$ in the complexification of $W$, we have
\begin{equation*}
\langle (L_R + it_* J)w, w \rangle = R\|w\|^2 + it_* \langle Jw, w \rangle \ge (R - |t_*|\|J\|)\|w\|^2 > 0,
\end{equation*}
so $(L_R + it_* J)|_W > 0$. By \eqref{eq:LR-form} and the $J$-orthogonality $J(W,\mathcal{X}_1)=0$, the form $L_R + it_* J$ decouples along $D(L) = W \oplus D_1$, whence $n^-(L_R + it_* J) = m_1$. Consequently,
\begin{equation*}
\min_{t\in\mathbb{R}} n^-(L_R + itJ) \le \min_{t\in\mathbb{R}} n^-(q_{1,t}).
\end{equation*}
Conversely, since $(L_R + itJ)|_{D_1} = q_t|_{D_1} = q_{1,t}$ for all $t\in\mathbb{R}$, we have $n^-(L_R + itJ) \ge n^-(q_{1,t})$, and thus
\begin{equation*}
\min_{t\in\mathbb{R}} n^-(L_R + itJ) = \min_{t\in\mathbb{R}} n^-(q_{1,t}).
\end{equation*}
Applying Corollary~\ref{cor1} to $JL_R$, we obtain
\begin{equation*}
N_+(JL_R) \le 2 \min_{t \in \mathbb{R}} n^-(L_R + itJ) - n^-(L_R) - k_0 = 2 \min_{t \in \mathbb{R}} n^-(q_{1,t}) - (n^-(L) - 2l) - k_0.
\end{equation*}

Finally, by the orthogonal decomposition of $q_t$ along $W \oplus D_1$, we have
\begin{equation*}
n^-(q_t) = n^-(q_t|_W) + n^-(q_{1,t}) \qquad \text{for all } t \in \mathbb{R}.
\end{equation*}
Since $W$ is a $2l$-dimensional symplectic subspace, it admits an $l$-dimensional Lagrangian subspace $Y \subset W$. On the complexification of $Y$, the symplectic term $J(u,v)$ vanishes identically, while $L|_W < 0$, which implies $q_t|_{Y} < 0$ and hence $n^-(q_t|_W) \ge l$. It follows that $n^-(q_{1,t}) \le n^-(q_t) - l$ for all $t \in \mathbb{R}$. Therefore,
\begin{equation*}
2 \min_{t \in \mathbb{R}} n^-(q_{1,t}) - (n^-(L) - 2l) - k_0 \le 2 \min_{t \in \mathbb{R}} n^-(L + itJ) - n^-(L) - k_0.
\end{equation*}
This completes the proof.
\end{proof}

\section{Spectral stability of parametrically driven stationary solutions}\label{sec:application}

In this section, we apply the abstract stability and instability criteria developed in Sections~\ref{sec:pro-results}--\ref{sec:main-result-proof} to the spectral stability of the stationary solutions of equation \eqref{eq:damped-pdnls}. We first consider the case of zero damping and establish Theorem~\ref{thm3} by analyzing the linearized operators on the even and odd subspaces. We then characterize the first instability threshold for $1\leq\kappa<2$ and prove Theorem~\ref{thm4}. Finally, we extend the stability criterion in Theorem~\ref{thm4}\ref{thm4-i} to arbitrary nonnegative
damping and prove Corollary~\ref{cor:damped-stability}. For small damping, we further determine the first instability threshold in Corollary~\ref{cor:small-damping-threshold}.

\subsection{Explicit spectral stability criterion}

We first consider the case $\rho=0$, for which
$L=L_\delta|_{\delta=0}$. Under the parity decomposition $\mathcal{X} = H_e \oplus H_o$ from Section~\ref{sec:pro-results}, the operator reduces to $JL = (JL_e) \oplus (JL_o)$. To verify Hypothesis~\ref{hyp:main} for $0 < \varepsilon < 1$ and analyze the spectral properties of $L_e$ and $L_o$, we introduce the constant and functions
\begin{equation}
a_\kappa = \kappa(\kappa + 2), \quad q_\kappa(X) = \left( \frac{\kappa + 1}{2} \right)^{\frac{1}{2\kappa}} \operatorname{sech}^{\frac{1}{\kappa}}(\kappa X), \quad e_\kappa = \frac{q_\kappa}{\|q_\kappa\|_{L^2}}.
\end{equation}
Clearly, $q_\kappa, e_\kappa \in L_e^2(\mathbb{R})$ and $q_\kappa' \in L_o^2(\mathbb{R})$. The spectra of $D_\kappa$ and $C_\kappa$ are characterized by the following lemma.

\begin{lemma}\label{lem:DK-CK}
For any $\kappa \ge 1$, the operators $D_\kappa$ and $C_\kappa$ satisfy:
\begin{enumerate}[label=(\roman*), ref=(\roman*)]
\item \label{item:lem-i} $\ker D_\kappa = \operatorname{span}\{e_\kappa\}$ and $D_\kappa|_{e_\kappa^\perp} \ge I$;
\item \label{item:lem-ii}  $-a_\kappa$ is the unique negative eigenvalue of $C_\kappa$ (which is simple and admits an even eigenfunction), $\ker C_\kappa = \operatorname{span}\{q_\kappa'\}$, and $\sigma(C_\kappa) \setminus \{-a_\kappa, 0\} \subset [1, \infty)$;
\item \label{item:lem-iii} $C_\kappa|_{L^2_o(\mathbb{R})} \ge 0$, whereas $C_\kappa|_{L^2_e(\mathbb{R})}$ is invertible with $n^-(C_\kappa|_{L^2_e(\mathbb{R})}) = 1$, and its bounded inverse $T_\kappa := \left(C_\kappa|_{L^2_e(\mathbb{R})}\right)^{-1}$ satisfies $T_\kappa \le I$.
\end{enumerate}
\end{lemma}
\begin{proof}
To establish the spectral properties of $D_\kappa$ and $C_\kappa$, we introduce the first-order differential operators
\begin{equation*}
P_\kappa = \partial_X + \tanh(\kappa X), \qquad Q_\kappa = \partial_X + (\kappa+1)\tanh(\kappa X).
\end{equation*}
By direct calculation, we obtain
\begin{align}
D_\kappa &= P_\kappa^* P_\kappa, &
P_\kappa P_\kappa^* &= -\partial_X^2 + 1 + (\kappa-1)\operatorname{sech}^2(\kappa X) \ge I, \label{eq:P-factor} \\
C_\kappa + a_\kappa &= Q_\kappa^* Q_\kappa, &
D_\kappa + a_\kappa &= Q_\kappa Q_\kappa^*, \label{eq:Q-factor}
\end{align}
where we used $\kappa \ge 1$ and $1 + a_\kappa = 1 + \kappa(\kappa+2) = (\kappa+1)^2$.

We now prove \ref{item:lem-i}. It follows from \eqref{eq:P-factor} that $D_\kappa \ge 0$ with domain $ H^2(\mathbb{R})$, and
\begin{equation*}
\langle D_\kappa f, f \rangle = \|P_\kappa f\|_{L^2}^2 \quad \text{for all } f \in H^2(\mathbb{R}).
\end{equation*}
Thus $D_\kappa f = 0$ if and only if $P_\kappa f = 0$, whose solutions take the form $f(X) = c\operatorname{sech}^{1/\kappa}(\kappa X)$ for some $c\in\mathbb{R}$, so $\ker D_\kappa = \operatorname{span}\{e_\kappa\}$.

Recall the spectral identity $\sigma(T^*T)\setminus\{0\} = \sigma(TT^*)\setminus\{0\}$ for any closed densely defined operator $T$. Since $P_\kappa P_\kappa^* \ge I$, we conclude that
\begin{equation*}
\sigma(D_\kappa)\setminus\{0\} = \sigma(P_\kappa P_\kappa^*)\setminus\{0\} \subset [1,\infty).
\end{equation*}

Since $D_\kappa$ leaves $\operatorname{span}\{e_\kappa\}$ and $e_\kappa^\perp$ invariant and $\ker(D_\kappa|_{e_\kappa^\perp}) = \{0\}$, we deduce that $\sigma(D_\kappa|_{e_\kappa^\perp}) = \sigma(D_\kappa)\setminus\{0\} \subset [1, \infty)$. By the spectral theorem,
\begin{equation*}
\inf_{\|x\|_{L^2}=1,\ x \in e_\kappa^\perp \cap H^2(\mathbb{R})} \langle D_\kappa x, x \rangle = \inf \sigma(D_\kappa|_{e_\kappa^\perp}) \ge 1,
\end{equation*}
which proves $D_\kappa|_{e_\kappa^\perp} \ge I$.

To prove \ref{item:lem-ii}, we note from \ref{item:lem-i} that $\sigma(D_\kappa) \subset \{0\} \cup [1, \infty)$. Then identity \eqref{eq:Q-factor} directly yields
\begin{equation*}
\sigma(Q_\kappa Q_\kappa^*) = \sigma(D_\kappa + a_\kappa) \subset \{a_\kappa\} \cup [1 + a_\kappa, \infty).
\end{equation*}
Since $a_\kappa > 0$, we have $0 \notin \sigma(Q_\kappa Q_\kappa^*)$. By the spectral identity for closed densely defined operators, it follows that
\begin{equation*}
\sigma(Q_\kappa^* Q_\kappa) \subset \{0, a_\kappa\} \cup [1 + a_\kappa, \infty).
\end{equation*}
Since $C_\kappa = Q_\kappa^* Q_\kappa - a_\kappa$, it follows immediately that
\begin{equation*}
\sigma(C_\kappa) \subset \{-a_\kappa, 0\} \cup [1, \infty).
\end{equation*}

First, solving $Q_\kappa f = 0$ yields a one-dimensional kernel spanned by an even function, which implies that $-a_\kappa$ is a simple eigenvalue of $C_\kappa$ with an even eigenfunction.

Second, identity \eqref{eq:Q-factor} directly gives the commutation relation $C_\kappa Q_\kappa^* = Q_\kappa^* D_\kappa$ on $H^3(\mathbb{R})$. Since $D_\kappa q_\kappa = 0$, we have $C_\kappa (Q_\kappa^* q_\kappa) = 0$; a direct calculation gives
\begin{equation*}
Q_\kappa^* q_\kappa = (-\partial_X + (\kappa+1)\tanh(\kappa X))q_\kappa = (\kappa+2)\tanh(\kappa X)q_\kappa = -(\kappa+2)q_\kappa' \neq 0,
\end{equation*}
so $q_\kappa' \in \ker C_\kappa$. Conversely, for any $u \in \ker C_\kappa$, we deduce $D_\kappa (Q_\kappa u) = 0$, hence $Q_\kappa u = c_0 q_\kappa$ for some $c_0\in\mathbb{R}$ by \ref{item:lem-i}. Applying $Q_\kappa^*$ to both sides yields $a_\kappa u = c_0 Q_\kappa^* q_\kappa$, and thus $\ker C_\kappa = \operatorname{span}\{q_\kappa'\}$. Combining these results with $\sigma_{\mathrm{ess}}(C_\kappa) \subset [1, \infty)$, we conclude that
\begin{equation*}
\sigma(C_\kappa) \subset \{-a_\kappa, 0\} \cup [1, \infty).
\end{equation*}
To prove \ref{item:lem-iii}, since the unique negative eigenvalue $-a_\kappa$ corresponds to an even eigenfunction, we have $\sigma(C_\kappa|_{L^2_o(\mathbb{R})}) \subset \{0\} \cup [1,\infty)$ and thus $C_\kappa|_{L^2_o(\mathbb{R})} \ge 0$. Conversely, $\ker C_\kappa = \operatorname{span}\{q_\kappa'\} \subset L^2_o(\mathbb{R})$, so $\ker(C_\kappa|_{L^2_e(\mathbb{R})}) = \{0\}$ and $\sigma(C_\kappa|_{L^2_e(\mathbb{R})}) \subset \{-a_\kappa\} \cup [1,\infty)$. Hence $C_\kappa|_{L^2_e(\mathbb{R})}$ is invertible with bounded inverse $T_\kappa = (C_\kappa|_{L^2_e(\mathbb{R})})^{-1}$ on $L^2_e(\mathbb{R})$, whose spectrum satisfies
\begin{equation*}
\sigma(T_\kappa) \subset \left\{ -\frac{1}{a_\kappa} \right\} \cup \left[ 0,1 \right] \subset \left[ -\frac{1}{a_\kappa}, 1 \right].
\end{equation*}
In particular, $\sup_{\lambda\in\sigma(T_\kappa)} \lambda \le 1$, which implies $T_\kappa \le I$ on $L^2_e(\mathbb{R})$.
\end{proof}
\begin{lemma}\label{lem:Lo-Le-ess}
Assume that $0 < \varepsilon < 1$. Then $L_o \ge 0$ and
\begin{equation*}
\sigma_{\mathrm{ess}}(JL) \subset i(-\infty, -\sqrt{1-\varepsilon}\,] \cup i[\sqrt{1-\varepsilon}, \infty).
\end{equation*}
Consequently, $N_+(JL_o) = 0$. Moreover, on the even subspace $H_e$, we have $n^-(L_e) = 2$ and $\ker L_e = \{0\}$.
\end{lemma}

\begin{proof}
Since $e_\kappa \in L^2_e(\mathbb{R})$, we have $L^2_o(\mathbb{R}) \subset e_\kappa^\perp$. By items \ref{item:lem-i} and \ref{item:lem-iii} of Lemma \ref{lem:DK-CK}, it follows that
\begin{equation*}
C_\kappa|_{L^2_o(\mathbb{R})} \ge 0 \quad \text{and} \quad (D_\kappa - \varepsilon)|_{L^2_o(\mathbb{R})} \ge (1 - \varepsilon)I > 0,
\end{equation*}
which implies $L_o \ge 0$ and consequently $N_+(JL_o) = 0$.

On $H_e$, combining the orthogonal decomposition $L^2_e(\mathbb{R}) = \operatorname{span}\{e_\kappa\} \oplus (e_\kappa^\perp \cap L^2_e(\mathbb{R}))$ with Lemma \ref{lem:DK-CK} \ref{item:lem-i}, we find that $(D_\kappa - \varepsilon)|_{L^2_e(\mathbb{R})}$ is invertible with exactly one negative eigenvalue $-\varepsilon$. Together with Lemma \ref{lem:DK-CK} \ref{item:lem-iii}, this yields
\begin{equation*}
\ker L_e = \{0\} \quad \text{and} \quad n^-(L_e) = 2.
\end{equation*}

Next, we define
\begin{equation*}
\begin{cases}
L_1 = -\partial_X^2 + 1, \\
L_2 = -\partial_X^2 + 1 - \varepsilon
\end{cases}
\quad\text{and}\quad
A_\infty = \begin{pmatrix} 0 & -L_2 \\ L_1 & 0 \end{pmatrix}.
\end{equation*}
A straightforward calculation gives $A_\infty^2 = -L_1 L_2 I_2$. Since $L_1 \ge I$ and $L_2 \ge (1-\varepsilon)I$, it follows that $L_1 L_2 \ge (1-\varepsilon)I$, and thus $\sigma(A_\infty^2) \subset (-\infty, -(1-\varepsilon)]$. By the spectral mapping theorem, we obtain
\begin{equation*}
\sigma_{\mathrm{ess}}(A_\infty) \subset \sigma(A_\infty) \subset i\bigl(-\infty, -\sqrt{1-\varepsilon}\,\bigr] \cup i\bigl[\sqrt{1-\varepsilon}, \infty\bigr).
\end{equation*}
Since $C_\kappa - L_1$ and $(D_\kappa - \varepsilon) - L_2$ both decay to zero at infinity, $JL - A_\infty$ is a relatively compact perturbation of $A_\infty$. By the invariance of the Fredholm essential spectrum under relatively compact perturbations, we conclude that
\begin{equation*}
\sigma_{\mathrm{ess}}(JL) = \sigma_{\mathrm{ess}}(A_\infty).
\end{equation*}
This completes the proof.
\end{proof}

Combining Lemmas~\ref{lem:DK-CK} and~\ref{lem:Lo-Le-ess}, we see that $0 \notin \sigma_{\mathrm{ess}}(L_e)$ and $n^-(L_e) = 2 < \infty$ whenever $0 < \varepsilon < 1$, so $L_e$ satisfies Hypothesis~\ref{hyp:main}. To evaluate the reduced quantities on the even subspace $L_e^2(\mathbb{R})$ in the proof of Theorem~\ref{thm3}, we write $e := e_\kappa$ for fixed $\kappa \ge 1$, and let $P$ denote the orthogonal projection of $L_e^2(\mathbb{R})$ onto $\operatorname{span}\{e\}$, with $Q = I - P$.

\begin{lemma}\label{lem:beta-kappa}
On $L^2_e(\mathbb{R})$, the following identities hold:
\begin{equation*}
C_e^{-1} e = -\frac{1}{2\kappa} e - \frac{X}{2} e', \qquad
\langle C_e^{-1} e, e \rangle = \frac{\kappa - 2}{4\kappa}.
\end{equation*}
Moreover, setting $w := Q C_e^{-1} e$, we have
\begin{equation*}
w = -\frac{1}{4} e - \frac{X}{2} e' = \frac{1}{8} D_e(X^2 e),\quad \text{and} \quad
\beta_\kappa := \langle w, (D_e|_{e^\perp})^{-1} w \rangle = \frac{\psi_1(1/\kappa)}{32\kappa^2},
\end{equation*}
where $\psi_1(s) = \sum_{n=0}^\infty (n+s)^{-2}$ for $s > 0$.
\end{lemma}
\begin{proof}
We begin with the difference between the two operators. A direct computation gives $C_\kappa - D_\kappa = -2\kappa(\kappa+1)\operatorname{sech}^2(\kappa X)$. Since $D_\kappa e = 0$, rearranging the definition of $D_\kappa$ immediately yields
\begin{equation*}
e'' = e - (\kappa+1)\operatorname{sech}^2(\kappa X)e.
\end{equation*}

Differentiating both sides of $D_\kappa e = 0$ with respect to $X$, we express the action of $D_\kappa$ on $e'$ in terms of $e$:
\begin{equation*}
D_\kappa e' = -2\kappa(\kappa+1)\operatorname{sech}^2(\kappa X)\tanh(\kappa X)e.
\end{equation*}
Combining this with the identity $P_\kappa e = 0$, we further simplify to obtain
\begin{equation}\label{eq:4.6}
D_\kappa e' = 2\kappa(\kappa+1)\operatorname{sech}^2(\kappa X)e'.
\end{equation}

We next compute the action of $C_\kappa$ on $Xe'$, which is a key intermediate step for constructing the inverse operator. Using identity \eqref{eq:4.6}, a straightforward expansion gives
\begin{equation*}
C_\kappa(Xe') = -2e'' + X\bigl(D_\kappa e' - 2\kappa(\kappa+1)\operatorname{sech}^2(\kappa X)e'\bigr) = -2e''.
\end{equation*}

With the above preparations, we verify the explicit form of $C_e^{-1}$. Since $C_\kappa e = (C_\kappa - D_\kappa)e$, substituting the difference formula and the expression for $e''$ yields
\begin{equation*}
C_\kappa\left( -\frac{1}{2\kappa}e - \frac{X}{2}e' \right)
= -\frac{1}{2\kappa}\bigl[-2\kappa(\kappa+1)\operatorname{sech}^2(\kappa X)e\bigr] - \frac{1}{2}(-2e'')
= e.
\end{equation*}
As $-\frac{1}{2\kappa}e - \frac{X}{2}e' \in H^2(\mathbb{R}) \cap L^2_e(\mathbb{R})$ and $C_e$ is invertible by  Lemma \ref{lem:DK-CK} \ref{item:lem-iii}, we conclude that
\begin{equation*}
C_e^{-1}e = -\frac{1}{2\kappa}e - \frac{X}{2}e'.
\end{equation*}

To evaluate the inner product $\langle C_e^{-1}e, e \rangle$, we use the normalization $\|e\|_{L^2}=1$ and integrate by parts:
\begin{equation*}
\langle C_e^{-1}e, e \rangle = -\frac{1}{2\kappa}\int_\mathbb{R} e^2 dX - \frac{1}{2}\int_\mathbb{R} Xe'e \,dX = -\alpha_\kappa.
\end{equation*}
By the definition of the orthogonal projection $Q = I - P$, we project $C_e^{-1}e$ onto $e^\perp$ to obtain
\begin{equation*}
w = QC_e^{-1}e = \left( -\frac{1}{2\kappa}e - \frac{X}{2}e' \right) +\alpha_\kappa e = -\frac{1}{4}e - \frac{X}{2}e'.
\end{equation*}

Finally, we compute the action of $D_e$ on $X^2 e$. A direct expansion gives
\begin{equation*}
D_e(X^2 e) = X^2 D_\kappa e - 2e - 4Xe' = -2e - 4Xe' = 8w,
\end{equation*}
that is, $w = D_e(X^2 e)/8$.

Since $D_e e = 0$, the component of $X^2 e/8$ parallel to $\operatorname{span}\{e\}$ vanishes under $D_e$. Combined with the invertibility of $D_e|_{e^\perp}$, this yields
\begin{equation*}
(D_e|_{e^\perp})^{-1} w = Q\!\left(\frac{1}{8}X^2 e\right).
\end{equation*}

Using the self-adjointness of $Q$, the identity $Qw = w$, and integration by parts, we simplify the inner product defining $\beta_\kappa$ to obtain
\begin{equation}\label{beta-integ-exp}
\beta_\kappa = \left\langle w, \frac{1}{8}X^2 e \right\rangle = \frac{1}{16}\int_{\mathbb{R}} X^2 e^2\,dX.
\end{equation}

It remains to evaluate the integral in \eqref{beta-integ-exp}. Set $s = 1/\kappa > 0$ and make the change of variables $u = {(1+\tanh(\kappa X))}/{2} \in (0,1)$. Using the standard Beta function integral to compute the normalization constant of $e^2(X)$, we rewrite the target integral as
\begin{equation}\label{eq:4.8}
\int_{\mathbb{R}} X^2 e^2(X)\,dX = \frac{1}{4\kappa^2 B(s,s)} \int_0^1 \left(\ln\frac{u}{1-u}\right)^2 u^{s-1}(1-u)^{s-1}\,du.
\end{equation}

To evaluate the logarithmic integral, we introduce the auxiliary function
\begin{equation*}
F(t) = B(s+t, s-t) = \frac{\Gamma(s+t)\Gamma(s-t)}{\Gamma(2s)} = \int_0^1 \left(\frac{u}{1-u}\right)^t u^{s-1}(1-u)^{s-1}\,du, \quad |t|<s,
\end{equation*}
where $\Gamma$ is the Gamma function. Differentiating twice under the integral sign and evaluating at $t=0$, we find $F(0) = B(s,s)$ and $F''(0)$ matches the integral in \eqref{eq:4.8}. The identity thus simplifies to
\begin{equation*}
\int_{\mathbb{R}} X^2 e^2(X)\,dX = \frac{F''(0)}{4\kappa^2 F(0)}.
\end{equation*}

We compute $F''(0)/F(0)$ via logarithmic differentiation. Taking the logarithmic derivative of $F(t)$ yields
\begin{equation*}
\frac{F'(t)}{F(t)} = \psi(s+t) - \psi(s-t),
\end{equation*}
where $\psi(s) = \Gamma'(s)/\Gamma(s)$ is the digamma function. Since $F'(0) = 0$, differentiating once more at $t=0$ gives
\begin{equation*}
\frac{F''(0)}{F(0)} = \left(\frac{F'}{F}\right)'(0) = 2\psi'(s) = 2\psi_1\left(\frac{1}{\kappa}\right),
\end{equation*}
where $\psi_1$ is the trigamma function (see \cite{abramowitz1964handbook}). 
Substituting the above result back into the expression for $\beta_\kappa$ concludes the proof of the lemma.
\end{proof}

With Lemma~\ref{lem:beta-kappa} established, we are ready to prove Theorem~\ref{thm3}.

\begin{proof}[Proof of Theorem~\ref{thm3}]
Throughout the proof, we fix $1 \le \kappa < 2$ and work on the even subspace $L^2_e(\mathbb{R})$. We retain the simplified notation $e, C_e, D_e, P, Q$ from Lemma \ref{lem:beta-kappa}, and write $e^\perp$ for $e^\perp \cap L^2_e(\mathbb{R})$. The parameter constraint is equivalent to
\begin{equation*}
0 < h \le H_\kappa = \frac{m_\kappa}{2 + m_\kappa}
\iff
0 < \varepsilon = \frac{2h}{1+h} \le \frac{m_\kappa}{1 + m_\kappa} < 1.
\end{equation*}

For $0 < \varepsilon < 1$ and $0 \le z < 1-\varepsilon$, we define the self-adjoint operator on $e^\perp$ by
\begin{equation*}
R(\varepsilon,z) = Q\bigl(D_e - \varepsilon - z C_e^{-1}\bigr)Q\big|_{e^\perp}.
\end{equation*}

We first establish a uniform positive lower bound for $R(\varepsilon,z)$. By Lemma \ref{lem:DK-CK} \ref{item:lem-i} and \ref{item:lem-iii}, for any $u\in D(D_e)\cap e^\perp$ we have $\langle u, u \rangle \le \langle D_e u, u \rangle$ and $\langle C_e^{-1} u, u \rangle \le \langle u, u \rangle$. Substituting these into the inner product representation yields
\begin{equation*}
\langle R(\varepsilon,z) u, u \rangle
= \langle D_e u, u \rangle - \varepsilon \langle u, u \rangle - z \langle C_e^{-1} u, u \rangle
\ge (1 - \varepsilon - z) \langle D_e u, u \rangle.
\end{equation*}

Since $1-\varepsilon-z > 0$ and $D_e|_{e^\perp} \ge I$, it follows that $R(\varepsilon,z) \ge (1-\varepsilon-z) D_e|_{e^\perp} > 0$. Thus $R(\varepsilon,z)$ is boundedly invertible on $e^\perp$, and its inverse satisfies
\begin{equation}\label{eq:R-inv-bound}
R(\varepsilon,z)^{-1} \le \frac{1}{1-\varepsilon-z} (D_e|_{e^\perp})^{-1}.
\end{equation}
We may therefore define the real-valued function
\begin{equation*}
F(\varepsilon, z) = -\varepsilon + \alpha_\kappa z - z^2 \langle w, R(\varepsilon, z)^{-1} w\rangle, \qquad 0 \le z < 1 - \varepsilon.
\end{equation*}

We decompose the operator $D_e - \varepsilon - zC_e^{-1}$ with respect to the orthogonal splitting $L^2_e(\mathbb{R}) = \operatorname{span}\{e\} \oplus e^\perp$. By Lemma \ref{lem:beta-kappa}, the diagonal entry on $\operatorname{span}\{e\}$ evaluates to $-\varepsilon + \alpha_\kappa z$, and the operator admits the block matrix representation
\begin{equation*}
D_e - \varepsilon - zC_e^{-1} = \begin{pmatrix}
-\varepsilon + \alpha_\kappa z & H_1 \\
H_1^* & R(\varepsilon,z)
\end{pmatrix},
\end{equation*}
where $H_1 = P(D_e - \varepsilon - zC_e^{-1})Q: e^\perp \to \operatorname{span}\{e\}$ is the off-diagonal coupling operator.

Using the identities $D_e e = 0$ and $Qe = 0$, we directly simplify the adjoint action to $H_1^* e = -zw$. By the self-adjointness of $R(\varepsilon,z)^{-1}$, the target inner product reduces to
\begin{equation*}
\langle H_1 R(\varepsilon,z)^{-1} H_1^* e, e \rangle = z^2 \langle w, R(\varepsilon,z)^{-1} w \rangle.
\end{equation*}

We now diagonalize the block operator via a congruence transformation that eliminates off-diagonal couplings. The positive semidefiniteness of $D_e - \varepsilon - zC_e^{-1}$ is then equivalent to the nonnegativity of its upper-left Schur complement. Consequently,
\begin{equation*}
F(\varepsilon,z) = -\varepsilon + \alpha_\kappa z - \langle H_1 R(\varepsilon,z)^{-1} H_1^* e, e \rangle,
\end{equation*}
and we have
\begin{equation}\label{eq:equiv-pos}
D_e - \varepsilon - z C_e^{-1} \ge 0 \iff F(\varepsilon, z) \ge 0.
\end{equation}

On the other hand, combining the inverse bound \eqref{eq:R-inv-bound} with Lemma \ref{lem:beta-kappa}, we obtain
\begin{equation*}
\langle w, R(\varepsilon, z)^{-1} w\rangle \le \frac{\beta_\kappa}{1 - \varepsilon - z},
\end{equation*}
which yields the lower bound
\begin{equation*}
F(\varepsilon, z) \ge -\varepsilon + \alpha_\kappa z - \frac{\beta_\kappa z^2}{1 - \varepsilon - z}.
\end{equation*}
To decouple $\varepsilon$ from the optimization variable, we set $z = (1 - \varepsilon)y$ with $y \in [0, 1)$, and the bound becomes
\begin{equation*}
F(\varepsilon, (1-\varepsilon)y) \ge -\varepsilon + (1 - \varepsilon) g(y), \qquad g(y) := \alpha_\kappa y - \frac{\beta_\kappa y^2}{1 - y}.
\end{equation*}

A direct calculation gives $g''(y) = -2\beta_\kappa/(1-y)^3 < 0$, so $g$ is strictly concave on $[0,1)$ and attains its unique global maximum at
\begin{equation*}
y_\kappa = 1 - \sqrt{\frac{\beta_\kappa}{\alpha_\kappa + \beta_\kappa}} \in (0, 1),
\end{equation*}
with maximum value $g(y_\kappa) = \bigl(\sqrt{\alpha_\kappa + \beta_\kappa} - \sqrt{\beta_\kappa}\bigr)^2 = m_\kappa$. Setting $z_\kappa = (1 - \varepsilon)y_\kappa$ and using the parameter constraint $\varepsilon \le m_\kappa/(1 + m_\kappa)$, we conclude
\begin{equation}\label{lem:eqvi-semi-positive}
F(\varepsilon, z_\kappa) \ge -\varepsilon + (1 - \varepsilon) m_\kappa \ge 0,
\end{equation}
which implies $D_e - \varepsilon - z_\kappa C_e^{-1} \ge 0$ by the equivalence \eqref{eq:equiv-pos}.

Finally, we apply a block congruence transformation to diagonalize $L_e + i\sqrt{z_\kappa} J$, yielding a block-diagonal operator with entries $C_e$ and $D_e - \varepsilon - z_\kappa C_e^{-1}$. As congruence preserves the negative inertia index, \eqref{lem:eqvi-semi-positive} and Lemma \ref{lem:DK-CK} \ref{item:lem-iii} together give
\begin{equation*}
n^-(L_e + i\sqrt{z_\kappa} J) = n^-(C_e) + n^-(D_e - \varepsilon - z_\kappa C_e^{-1}) = 1.
\end{equation*}

Since $\ker L_e=\{0\}$ by Lemma~\ref{lem:Lo-Le-ess}, Corollary~\ref{cor1} yields
\begin{equation*}
0 \le N_+(JL_e) \le 2 \min_{t \in \mathbb{R}} n^-(L_e + itJ) - n^-(L_e) \le 0,
\end{equation*}
so $N_+(JL_e) = 0$. Alongside $N_+(JL_o) = 0$ from Lemma \ref{lem:Lo-Le-ess} and \eqref{eq:parity-Nplus}, this implies $N_+(JL) = 0$. Since $\sigma_{\mathrm{ess}}(JL) \subset i\mathbb{R}$ and the non-imaginary spectrum is symmetric about the imaginary axis, the full spectrum satisfies $\sigma(JL) \subset i\mathbb{R}$. This completes the proof.
\end{proof}

\subsection{\texorpdfstring{Sharp stability threshold for $\boldsymbol{1\leq\kappa<2}$}{Sharp stability threshold for 1 <= kappa < 2}}

We now proceed to characterize the first instability threshold for $1\leq\kappa<2$. Recall from the proof of Theorem~\ref{thm3} that the index condition $n^-(L_e+i\sqrt{z}J)=1$ is equivalent to the inequality $\varepsilon\leq\mu_\kappa(z)$. We begin by analyzing the global maximum of $\mu_\kappa$ on $[0,1)$.

\begin{lemma}\label{lem:global-peak}
For every $\kappa\in[1,2)$ and $z\in[0,1)$, the lowest spectral value $\mu_\kappa(z)$ defined in \eqref{2:global-max} is a simple isolated eigenvalue of $D_e-zC_e^{-1}$. Furthermore, $\mu_\kappa$ attains its global maximum at a unique point $z_c(\kappa)\in(0,1)$. Setting $\varepsilon_c(\kappa)=\mu_\kappa(z_c(\kappa))$, we have
\begin{equation*}
    0<\varepsilon_c(\kappa)<1-z_c(\kappa),\qquad
    \mu_\kappa'(z_c(\kappa))=0,\qquad
    \mu_\kappa''(z_c(\kappa))<0.
\end{equation*}
\end{lemma}

\begin{proof}
Fix $\kappa\in[1,2)$. For notational simplicity, we set $T=C_e^{-1}$, $M(z)=D_e-zT$, $\mu(z)=\mu_\kappa(z)$, and $e=e_\kappa$; we further extend $\mu$ to $z=1$ via the same formula.

Let $H_0 = -\partial_X^2 + 1$ on $L_e^2(\mathbb R)$. It follows from \eqref{1:CD-operators} and the resolvent identity that $M(z)$ is a relatively compact perturbation of $H_0 - z H_0^{-1}$. Since $\sigma_{\mathrm{ess}}(H_0) = [1,\infty)$, Weyl's theorem combined with the spectral theorem yields
\begin{equation*}
    \sigma_{\mathrm{ess}}(M(z))
    =\sigma_{\mathrm{ess}}(H_0-zH_0^{-1})
    =[1-z,\infty),\quad z\in[0,1].
\end{equation*}

By Lemma~\ref{lem:DK-CK}, we have $D_e|_{e^\perp}\geq I$ and $T\leq I$, and thus
\begin{equation*}
    \langle M(z)v,v\rangle\geq(1-z)\|v\|^2,
    \quad v\in D(D_e)\cap e^\perp.
\end{equation*}
Since $e^\perp$ is of codimension one, $M(z)$ has at most one eigenvalue below $1-z$, counting algebraic multiplicity. Consequently, if $\mu(z) < 1-z$, then $\mu(z)$ is a simple isolated eigenvalue.

We now show that $\mu(z)<1-z$ for all $z\in[0,1)$. For $1<\kappa<2$, by \cite[Lemma 3.5 and Theorem 3.7(a)]{chang2007spectra} with $p=2\kappa+1$ and the variational principle on the odd subspace, there exists a nonzero odd eigenfunction $f$ satisfying
\begin{equation*}
    P_\kappa C_\kappa P_\kappa^*f=z_0f,
    \qquad z_0\in(0,1).
\end{equation*}
Setting $u_0=C_\kappa P_\kappa^*f$, we have $D_eu_0=z_0Tu_0$, where $u_0$ is nonzero and even. After normalizing $\|u_0\|=1$, we obtain $0\leq\langle Tu_0,u_0\rangle\leq1$. Consequently, for $z\in[0,1)$,
\begin{equation*}
\begin{aligned}
    \mu(z)
    \leq\langle M(z)u_0,u_0\rangle
    =(z_0-z)\langle Tu_0,u_0\rangle
    \leq\max\{z_0-z,0\}<1-z.
\end{aligned}
\end{equation*}

For $\kappa=1$, let $b(X) = 1 - 2\operatorname{sech}^2 X$. We take a real even cutoff function $\chi \in C_c^\infty(\mathbb R)$ satisfying $0 \le \chi \le 1$ and $\chi \equiv 1$ on $[-1,1]$, and set $\chi_R(X) = \chi(X/R)$.
Using the identity $C_1 b = 1$ and rearranging terms, we obtain
\begin{equation*}
    T\chi_R - b\chi_R = T\bigl(2b'\chi_R' + b\chi_R''\bigr).
\end{equation*}
Since $b'\in L^2(\mathbb R)$ and $b\in L^\infty(\mathbb R)$, it follows from the scaling properties of $\chi_R$ that
\begin{equation*}
    \|\chi_R\|_2 \|T\chi_R - b\chi_R\|_2
    \leq C\bigl(R^{-1/2} + R^{-1}\bigr) \to 0
\end{equation*}
as $R\to\infty$, for some constant $C>0$ independent of $R$. Therefore, for any fixed $z\in[0,1)$, sending $R\to\infty$ yields
\begin{equation*}
\begin{aligned}
    \langle[M(z)-(1-z)I]\chi_R,\chi_R\rangle
    &=\|\chi_R'\|_2^2
    -2(1-z)\int_{\mathbb R}\operatorname{sech}^2 X \cdot \chi_R^2\,dX
    +z\langle b\chi_R - T\chi_R,\chi_R\rangle\\
    &\to -4(1-z) < 0.
\end{aligned}
\end{equation*}

Therefore, the inequality $\mu(z) < 1-z$ also holds for $\kappa=1$. Combining both cases, we conclude that for all $\kappa\in[1,2)$ and $z\in[0,1)$, $\mu_\kappa(z)$ is a simple isolated eigenvalue.

We next observe that the variational characterization $\mu(z)=\inf_{u\in D(D_e),\,\|u\|=1}\langle M(z)u,u\rangle$ implies that $\mu$ is continuous and concave on $[0,1]$. By Lemma~\ref{lem:beta-kappa} combined with standard perturbation theory, we have $\mu(0)=0$ and $\mu'(0)=-\langle Te,e\rangle=\alpha_\kappa>0$. Since $\mu(1)\leq 0$, the global maximum of $\mu$ is attained at some interior point $z_c\in(0,1)$, with $0<\varepsilon_c:=\mu(z_c)<1-z_c$.

Let $u(z)$ denote the real-analytic normalized eigenfunction associated with $\mu(z)$ near $z_c$, and set $u_c = u(z_c)$. Differentiating the eigenvalue equation $M(z)u(z)=\mu(z)u(z)$ with respect to $z$ yields $\mu'(z)=-\langle Tu(z),u(z)\rangle$. Since $\mu'(z_c)=0$, it follows that
\begin{equation*}
    (M(z_c)-\varepsilon_c I)u'(z_c)=Tu_c,\qquad
    \langle u'(z_c),u_c\rangle=0.
\end{equation*}
Since $T$ is injective, we immediately have $u'(z_c) \neq 0$. As $\varepsilon_c$ is the lowest simple isolated eigenvalue of $M(z_c)$, we conclude that
\begin{equation*}
\begin{aligned}
    \mu''(z_c)
    =-2\langle Tu_c,u'(z_c)\rangle
    =-2\langle(M(z_c)-\varepsilon_c I)u'(z_c),
    u'(z_c)\rangle<0.
\end{aligned}
\end{equation*}
The concavity of $\mu$ together with $\mu''(z_c)<0$ implies that $z_c$ is the unique global maximizer. This completes the proof.
\end{proof}

We next derive quantitative estimates near the critical exponent $\kappa=2$.

\begin{lemma}\label{lem:muc-ec}
For every $\kappa\in[1,2]$ and $z\in(-1/4,1/4)$, $\mu_\kappa(z)$ is a simple isolated eigenvalue of $D_e-zC_e^{-1}$ and depends analytically on $z$.
Moreover,
\begin{equation*}
    \mu_\kappa'(0)=\alpha_\kappa,\qquad
    \mu_\kappa''(0)=-2\beta_\kappa.
\end{equation*}
Furthermore, $z_c(\kappa)\to0$ as $\kappa\to2^-$.
\end{lemma}

\begin{proof}
We extend the definitions of $\alpha_\kappa$, $\beta_\kappa$
and $\mu_\kappa(z)$ in \eqref{2:def-alpha-beta} and \eqref{2:global-max} to
$\kappa\in[1,2]$ and $z\in(-1/4,1/4)$. Let $\Gamma=\{\lambda\in\mathbb C:|\lambda|=1/2\}$. By
Lemma~\ref{lem:DK-CK}\ref{item:lem-i}, we have $\sigma(D_e)\subset\{0\}\cup[1,\infty)$, so that
$\operatorname{dist}(\lambda,\sigma(D_e))\geq1/2$, and hence
$\|(\lambda-D_e)^{-1}\|\leq2$ for all $\lambda\in\Gamma$. Moreover, since
$a_\kappa=\kappa(\kappa+2)\geq3$ for $\kappa\in[1,2]$, Lemma~\ref{lem:DK-CK}\ref{item:lem-iii} yields $\sigma(C_e^{-1})\subset[-1/3,1]$, which implies $\|C_e^{-1}\|\leq1$. Writing
\begin{equation*}
    \lambda-(D_e-zC_e^{-1})
    =\bigl[I+zC_e^{-1}(\lambda-D_e)^{-1}\bigr](\lambda-D_e),
\end{equation*}
and noting that $\|zC_e^{-1}(\lambda-D_e)^{-1}\|\leq2|z|<1/2$ for $|z|<1/4$, we
see that $\Gamma\subset\rho(D_e-zC_e^{-1})$ uniformly in $\kappa\in[1,2]$ and
$|z|<1/4$. This allows us to define the Riesz projection
\begin{equation*}
    \Pi(z)=\frac{1}{2\pi i}\int_\Gamma
    \bigl(\lambda-(D_e-zC_e^{-1})\bigr)^{-1}\,d\lambda,
\end{equation*}
which is analytic in $z\in\mathbb C$ for $|z|<1/4$ and continuous in
$\kappa\in[1,2]$. By the resolvent identity, we obtain the norm estimate
\begin{equation*}
    \|\Pi(z)-\Pi(0)\|\leq\frac{2|z|}{1-2|z|}<1
    \qquad\text{for }|z|<1/4,
\end{equation*}
from which standard perturbation theory gives
$\dim\operatorname{Ran}\Pi(z)=\dim\operatorname{Ran}\Pi(0)=1$. For real
$z\in(-1/4,1/4)$, the operator $D_e-zC_e^{-1}$ is self-adjoint; since
$\|zC_e^{-1}\|\leq|z|$, standard spectral perturbation yields
\begin{equation*}
    \sigma(D_e-zC_e^{-1})\subset[-|z|,|z|]\cup[1-|z|,\infty).
\end{equation*}
Because $|z|<1/4<1/2<1-|z|$, the unique eigenvalue enclosed by $\Gamma$
coincides with $\mu_\kappa(z)$, which is therefore a simple isolated eigenvalue.

By analytic perturbation theory \cite{kato1995perturbation}, $\mu_\kappa(z)$ admits a holomorphic extension to $|z|<1/4$. Since the potentials of $C_e$ and $D_e$ depend continuously on $\kappa$ in $L^\infty(\mathbb R)$, this extension is jointly continuous in $(\kappa,z)$. By Cauchy's integral formula, it follows that $\mu_\kappa''(z)$ is jointly continuous on $[1,2]\times(-1/4,1/4)$.

We now compute the first two derivatives of $\mu_\kappa(z)$ at $z=0$. For fixed $\kappa\in[1,2]$, let $u(z)\in H^2(\mathbb R)\cap L_e^2(\mathbb R)$ be a
real-analytic normalized eigenfunction associated with $\mu_\kappa(z)$ for $z\in(-1/4,1/4)$, satisfying $u(0)=e$. Recalling that $\mu_\kappa(0)=0$, the pair $(u(z),\mu_\kappa(z))$ satisfies
\begin{equation*}
    D_eu(z)-zC_e^{-1}u(z)=\mu_\kappa(z)u(z),
    \qquad \|u(z)\|_{L^2}=1.
\end{equation*}
Differentiating the eigenvalue equation at $z=0$ yields
\begin{equation*}
    D_eu'(0)-C_e^{-1}e=\mu_\kappa'(0)e.
\end{equation*}
Taking the inner product with $e$ and using $D_ee=0$, we deduce from  Lemma~\ref{lem:beta-kappa} that
\begin{equation*}
    \mu_\kappa'(0)=-\langle C_e^{-1}e,e\rangle=\alpha_\kappa.
\end{equation*}
Differentiating once more at $z=0$ gives
\begin{equation*}
    D_eu''(0)-2C_e^{-1}u'(0)=\mu_\kappa''(0)e+2\mu_\kappa'(0)u'(0).
\end{equation*}
Meanwhile, differentiating the normalization condition at $z=0$ yields
$\langle u'(0),e\rangle=0$, so that $u'(0)\in e^\perp$. Taking the inner
product of the second-order equation with $e$ therefore reduces it to
$\mu_\kappa''(0)=-2\langle C_e^{-1}u'(0),e\rangle$. On the other hand, from the
first-order equation and the definition of $Q$, we have
$D_eu'(0)=QC_e^{-1}e=w$, and hence $u'(0)=(D_e|_{e^\perp})^{-1}w$. Substituting
this expression back and applying  Lemma~\ref{lem:beta-kappa} again, we obtain
\begin{equation*}
    \mu_\kappa''(0)=-2\langle(D_e|_{e^\perp})^{-1}w,w\rangle=-2\beta_\kappa
    =-\frac{\psi_1(1/\kappa)}{16\kappa^2}.
\end{equation*}
In particular, setting $\kappa=2$ and using the value $\psi_1(1/2)=\pi^2/2$ of
the trigamma function, we find $\mu_2''(0)=-\pi^2/128$.

By the joint continuity of $\mu_\kappa''(z)$ and the fact that
$\mu_\kappa'(0)\to0^+$ as $\kappa\to2^-$, there exist constants $0<\tau<1/4$ and
$\kappa_*\in(1,2)$ such that for all $\kappa\in(\kappa_*,2)$,
\begin{equation*}
    -\frac{3\pi^2}{256}\leq\mu_\kappa''(z)\leq-\frac{\pi^2}{256}
    \quad\text{for }0\leq z\leq\tau,
    \qquad 0<\mu_\kappa'(0)<\frac{\pi^2}{256}\tau.
\end{equation*}
Integrating these bounds over $[0,z]$ immediately yields the two-sided estimate
\begin{equation*}
    \alpha_\kappa-\frac{3\pi^2}{256}z\leq\mu_\kappa'(z)
    \leq\alpha_\kappa-\frac{\pi^2}{256}z,
    \qquad 0\leq z\leq\tau.
\end{equation*}
Since $\mu_\kappa'(0)>0$, $\mu_\kappa'(\tau)<0$, and $\mu_\kappa''(z)<0$ on
$[0,\tau]$, the function $\mu_\kappa$ admits a unique critical point in
$(0,\tau)$, which coincides with $z_c(\kappa)$ by Lemma~5.4 and the concavity
of $\mu_\kappa$. Evaluating the preceding two-sided estimate at $z=z_c(\kappa)$
and using $\mu_\kappa'(z_c)=0$, we deduce that
\begin{equation*}
    \frac{256}{3\pi^2}\alpha_\kappa\leq z_c(\kappa)
    \leq\frac{256}{\pi^2}\alpha_\kappa.
\end{equation*}
Consequently, $z_c(\kappa)\to0$ as $\kappa\to2^-$, which completes the proof.
\end{proof}

With Lemma~\ref{lem:muc-ec} established, we now complete the proof of Theorem~\ref{thm4}.

\begin{proof}[Proof of Theorem~\ref{thm4}]
Fix $\kappa\in[1,2)$ and write $z_c=z_c(\kappa)$, $\varepsilon_c=\varepsilon_c(\kappa)$ and $h_c=h_c(\kappa)$. Since $\varepsilon(h) = 2h/(1+h)$ is strictly increasing for $h > 0$ and satisfies $\varepsilon(h_c) = \varepsilon_c$, we have the equivalence
\begin{equation*}
0 < h \le h_c \iff 0 < \varepsilon \le \varepsilon_c.
\end{equation*}

We first prove part \ref{thm4-i}. Assume $0 < h \le h_c$, so that $0 < \varepsilon \le \varepsilon_c < 1$. By Lemma \ref{lem:global-peak}, $D_e - z_c C_e^{-1} \ge \varepsilon_c I$, and hence
\begin{equation*}
D_e - \varepsilon - z_c C_e^{-1} \ge 0.
\end{equation*}
Set $t_c = \sqrt{z_c}$. Applying the same block congruence argument as in Theorem \ref{thm3} yields
\begin{equation*}
n^-(L_e + i t_c J) = n^-(C_e) + n^-(D_e - \varepsilon - z_c C_e^{-1}) = 1.
\end{equation*}
Therefore, the minimal negative inertia index over all real $t$ satisfies
\begin{equation*}
\min_{t \in \mathbb{R}} n^-(L_e + i t J) = 1.
\end{equation*}
By Lemma \ref{lem:Lo-Le-ess}, $n^-(L_e) = 2$, $N_+(JL_o) = 0$ and $\sigma_{\mathrm{ess}}(JL) \subset i\mathbb{R}$. Substituting into the upper bound for $N_+(JL_e)$ gives
\begin{equation*}
0 \le N_+(JL_e) \le 2\min_{t \in \mathbb{R}} n^-(L_e + i t J) - n^-(L_e) = 0,
\end{equation*}
so $N_+(JL_e) = 0$. Together with $N_+(JL_o) = 0$ and \eqref{eq:parity-Nplus}, this gives $N_+(JL) = 0$, and spectral symmetry yields $\sigma(JL) \subset i\mathbb{R}$.

We further show that $H_\kappa<h_c(\kappa)$. Set $\varepsilon=2H_\kappa/(1+H_\kappa)$, and take $z=z_\kappa$ as in the proof of the explicit stability criterion. Write $A=D_e|_{e^\perp}$, $R=R(\varepsilon,z)$ and $c=1-\varepsilon-z>0$. Then
\begin{equation*}
    R-cA=(\varepsilon+z)(A-I)+zQ(I-C_e^{-1})Q.
\end{equation*}
Both terms are nonnegative, and equality at a nonzero $u\in D(A)$ would imply $D_eu=C_eu=u$, contradicting $C_e-D_e=-2\kappa(\kappa+1)\operatorname{sech}^2(\kappa X)$. Taking $u=R^{-1}w\neq0$, we obtain
\begin{equation*}
    \langle w,u\rangle^2
    \leq\beta_\kappa\langle Au,u\rangle
    <\frac{\beta_\kappa}{c}\langle w,u\rangle.
\end{equation*}
Hence $\langle w,R^{-1}w\rangle<\beta_\kappa/c$, which implies $F(\varepsilon,z_\kappa)>0$. Since $R\geq cI$, the Schur complement argument yields $\varepsilon_c(\kappa)\geq\mu_\kappa(z_\kappa)>\varepsilon$,
and therefore $H_\kappa<h_c(\kappa)$.

We now prove part \ref{thm4-ii}. Let $M(z) := D_e - z C_e^{-1}$ for $z \in \mathbb{C}$. By Lemma \ref{lem:global-peak}, $\varepsilon_c$ is a simple isolated eigenvalue of $M(z_c)$. Take a small circle $\Gamma_c$ centered at $\varepsilon_c$ enclosing no other spectrum of $M(z_c)$. For $z$ sufficiently close to $z_c$, the Riesz projection
\begin{equation*}
\Pi_c(z) = \frac{1}{2\pi i} \int_{\Gamma_c} (\xi - M(z))^{-1}\,d\xi
\end{equation*}
satisfies $\dim \operatorname{Ran} \Pi_c(z) = 1$. The corresponding eigenvalue $\mu(z)$ is holomorphic near $z_c$, agrees with $\mu_\kappa(z)$ on the real line, and satisfies $\mu(\bar{z}) = \overline{\mu(z)}$.

Let $F_0(z) := \mu(z) - \varepsilon_c$. By Lemma \ref{lem:global-peak}, at $z = z_c$ we have
\begin{equation*}
F_0(z_c) = F_0'(z_c) = 0, \quad F_0''(z_c) < 0,
\end{equation*}
so $z_c$ is a double zero of $F_0$. Choose $r > 0$ such that $\mu$ is holomorphic on $|z - z_c| \le r$ and $z_c$ is the only zero of $F_0$ there, and set $s_0 = \min_{|z - z_c| = r} |F_0(z)| > 0$. For any $0 < s < \min\{s_0, 1 - \varepsilon_c\}$, put $\varepsilon = \varepsilon_c + s$, which corresponds to $h \in (h_c, h_c + \delta_\kappa)$ for small $\delta_\kappa > 0$. Let $F_s(z) = F_0(z) - s$. Then
\begin{equation*}
|F_s(z) - F_0(z)| = s < |F_0(z)| \quad \text{on } |z - z_c| = r.
\end{equation*}
By Rouch\'e's theorem, $F_s$ has exactly two roots (counted with multiplicity) in $|z - z_c| < r$. Since $z_c$ is the global maximizer of $\mu_\kappa$ on $(0,1)$, $F_s(z) < 0$ for all real $z$ near $z_c$, so no roots lie on the real axis. The symmetry $F_s(\bar{z}) = \overline{F_s(z)}$ implies the two roots form a non-real conjugate pair $z = a \pm ib$ with $b \neq 0$.

Finally, recall the eigenvalue correspondence for $JL_e$: for any $\lambda \in \mathbb{C}$ with $z = -\lambda^2$,
\begin{equation}\label{eq:eig-equiv}
\lambda \in \sigma_p(JL_e) \iff \varepsilon \in \sigma_p(D_e - z C_e^{-1}).
\end{equation}
Applying \eqref{eq:eig-equiv} to the non-real root $z = a + ib$ ($b \neq 0$) of $F_s(z) = 0$, any solution to $\lambda^2 = -z$ satisfies $\lambda \notin \mathbb{R} \cup i\mathbb{R}$. By spectral symmetry of the real operator $JL_e$, both $\lambda$ and $\bar{\lambda}$ lie in the open right half-plane when $\operatorname{Re}\lambda > 0$, so $N_+(JL_e) \ge 2$. On the other hand, the general inertia bound gives $N_+(JL_e) \le n^-(L_e) = 2$, and thus $N_+(JL_e) = 2$. Since $\varepsilon < 1$, Lemma \ref{lem:Lo-Le-ess} yields $N_+(JL_o) = 0$. Combining this with \eqref{eq:parity-Nplus} gives $N_+(JL) = 2$.
Thus, by spectral symmetry, the spectrum of $JL$ outside the imaginary axis consists of a single quartet of simple eigenvalues in $\mathbb C\setminus(\mathbb R\cup i\mathbb R)$.

Lastly, we prove part~\ref{thm4-iii}. As $\kappa \to 2^-$, we have $\alpha_\kappa/(2-\kappa) \to 1/8$ and $\beta_\kappa \to \beta_2 = \pi^2/256$. Using the closed-form expression for $m_\kappa$ and passing to the limit, we obtain
\begin{equation*}
\lim_{\kappa \to 2^-} \frac{H_\kappa}{(2-\kappa)^2} = \frac{1}{2\pi^2}.
\end{equation*}

We next analyze the true critical threshold $h_c(\kappa)$. By Lemma~\ref{lem:muc-ec}, $z_c(\kappa) \to 0$ as $\kappa \to 2^-$. By the joint continuity of $\mu_\kappa''(z)$, we have $\mu_\kappa''(z)\to\mu_2''(0)=-\pi^2/128$ as $(\kappa,z)\to(2,0)$. Applying Taylor's formula and the critical point condition $\mu_\kappa'(z_c) = 0$, we derive the leading-order asymptotics
\begin{equation*}
\lim_{\kappa \to 2^-}\frac{z_c(\kappa)}{2-\kappa} = \frac{16}{\pi^2}, \qquad
\lim_{\kappa \to 2^-}\frac{\varepsilon_c(\kappa)}{(2-\kappa)^2} = \frac{1}{\pi^2}.
\end{equation*}
Since $h_c(\kappa)=\varepsilon_c(\kappa)/(2-\varepsilon_c(\kappa))$ and $\varepsilon_c(\kappa)\to 0$, we obtain
\begin{equation*}
     \lim_{\kappa\to2^-}
    \frac{h_c(\kappa)}{(2-\kappa)^2}
    =\frac{1}{2\pi^2}.
\end{equation*}
This completes the proof.
\end{proof}
\begin{remark}\label{rem:jordan-block}
At the critical threshold $h=h_c(\kappa)$, although $\varphi_{\kappa,h_c}$ is spectrally stable by Theorem~\ref{thm4}, the eigenvalue $\lambda_c=i\sqrt{z_c}$ of $JL_e$ is non-semisimple. Indeed, by Lemmas~\ref{lem:Lo-Le-ess} and~\ref{lem:global-peak}, $\lambda_c$ lies outside the essential spectrum, and the reduction leading to~\eqref{eq:eig-equiv} shows that its geometric multiplicity is one. Moreover, the local spectral analysis in the proof of Theorem~\ref{thm4}\ref{thm4-ii} shows that $\lambda_c$ is isolated and that, as $\varepsilon$ increases slightly beyond $\varepsilon_c$, exactly two simple eigenvalues lie in a sufficiently small fixed neighborhood of $\lambda_c$. By the invariance of the rank of the associated Riesz projection, $\lambda_c$ has algebraic multiplicity two and hence admits a single Jordan block of size two.
\end{remark}

We conclude this section by considering the case of nonnegative damping.

\begin{proof}[Proof of Corollary~\ref{cor:damped-stability}]
The condition $\rho<r\leq\sqrt{\rho^2+{h}_{c}^{2}(\kappa)}$ is equivalent to $0<h\leq h_c(\kappa)$. By Theorem~\ref{thm4}\ref{thm4-i}, we have $\sigma(JL)\subset i\mathbb R$.
Direct calculation gives
\begin{equation*}
    (JL_\delta)^2=(JL)^2+\delta^2 I.
\end{equation*}
By the polynomial spectral mapping theorem,
\begin{equation*}
    \sigma((JL_\delta)^2)= \sigma((JL)^2)+\delta^2 \subset(-\infty,\delta^2].
\end{equation*}
Consequently,
\begin{equation*}
     \sigma(JL_\delta) \subset[-\delta,\delta]\cup i\mathbb R \subset\{\lambda\in\mathbb C: |\operatorname{Re}\lambda|\leq\delta\}.
\end{equation*}
Thus the stationary solution $\psi_{\kappa,r,\rho}$ is spectrally stable.
\end{proof}

\begin{proof}[Proof of Corollary~\ref{cor:small-damping-threshold}]
Fix $\kappa\in[1,2)$. For notational simplicity, we denote $z_c=z_c(\kappa)$, $\varepsilon_c=\varepsilon_c(\kappa)$ and $m_2=\mu_\kappa''(z_c)<0$. By Theorem~\ref{thm4}\ref{thm4-i}, if $0<\varepsilon\leq\varepsilon_c$, then $\sigma(JL)\subset i\mathbb R$. Following the proof of Corollary~\ref{cor:damped-stability}, we obtain $\sigma(JL_\delta)\subset[-\delta,\delta]\cup i\mathbb R$. It remains to consider $\varepsilon>\varepsilon_c$ sufficiently close to $\varepsilon_c$.

Let $\mu(z)$ be the holomorphic extension of $\mu_\kappa$ near $z_c$ constructed in the proof of Theorem~\ref{thm4}. Since $\mu(z_c)=\varepsilon_c$, $\mu'(z_c)=0$ and $\mu''(z_c)=m_2<0$, we have
\begin{equation*}
    \varepsilon_c-\mu(z)=(z-z_c)^2q(z),
    \qquad q(z_c)=-\frac{m_2}{2}>0,
\end{equation*}
where $q(z)$ is holomorphic near $z_c$. Let $w(z)=(z-z_c)\sqrt{q(z)}$, where the holomorphic square root of $q$ is chosen to be positive at $z_c$. It follows that $\mu(z)=\varepsilon_c-w(z)^2$, $w(z_c)=0$ and $w'(z_c)=\sqrt{-m_2/2}$. By the holomorphic inverse function theorem, there exists a local inverse $g$ of $w$ near zero. By the symmetry $\mu(\bar z)=\overline{\mu(z)}$ and the choice of the square root, we have $g(\bar\zeta)=\overline{g(\zeta)}$, and hence
\begin{equation*}
    g(\zeta)=z_c+\sqrt{-\frac{2}{m_2}}\,\zeta
    +\sum_{j\geq2}c_j\zeta^j,\qquad c_j\in\mathbb R.
\end{equation*}
For sufficiently small $s=\varepsilon-\varepsilon_c>0$, the two roots of $\mu(z)=\varepsilon_c+s$ near $z_c$ are given by
\begin{equation*}
     z_\pm(s)=g(\pm i\sqrt{s})=a(s)\pm ib(s), \qquad b(s)>0.
\end{equation*}
From the expansion of $g$, it follows that $a(s)$ and $b(s)^2$ extend real-analytically to $s=0$ and satisfy
\begin{equation*}
    a(s)=z_c+O(s),\qquad b(s)^2=-\frac{2}{m_2}s+O(s^2).
\end{equation*}

By \eqref{eq:eig-equiv} and Theorem~\ref{thm4}\ref{thm4-ii}, the spectrum of $JL$ outside the imaginary axis consists of a single quartet of eigenvalues satisfying $\Lambda^2=-a(s)\pm ib(s)$. Since $(JL_\delta)^2=(JL)^2+\delta^2I$, by the spectral mapping theorem and spectral symmetry, the spectrum of $JL_\delta$ outside $[-\delta,\delta]\cup i\mathbb R$ consists precisely of the four roots of
\begin{equation*}
     \lambda^2=\delta^2-a(s)\pm ib(s).
\end{equation*}
Let $\lambda=u+iv$ be one of these roots. Then $a(s)=\delta^2-u^2+v^2$ and $b(s)^2=4u^2v^2$. Consequently,
\begin{equation*}
    b(s)^2-4\delta^2a(s)=4(u^2-\delta^2)(v^2+\delta^2).
\end{equation*}
Since $v\neq0$, the stationary solution is spectrally stable if and only if $b(s)^2\leq4\delta^2a(s)$. Note that $\delta=\rho(2-\varepsilon_c-s)/2$ and $a(0)=z_c>0$. We define
\begin{equation*}
    G(s):=\frac{b(s)^2}{a(s)(2-\varepsilon_c-s)^2}.
\end{equation*}
Then the spectral stability condition is equivalent to $G(s)\leq\rho^2$ for sufficiently small $s>0$. By the analyticity of $a(s)$ and $b(s)^2$, the function $G$ is real-analytic near zero and satisfies
\begin{equation*}
     G(0)=0,\qquad G'(0)=-\frac{2}{m_2z_c(2-\varepsilon_c)^2}>0.
\end{equation*}
Choose $s_1>0$ sufficiently small so that the preceding conclusions hold for $0<s\leq s_1$ and $G'(s)>0$ for all $s\in[0,s_1]$. For $0\leq\rho<\sqrt{G(s_1)}$, let $s_\rho=G^{-1}(\rho^2)$ and define
\begin{equation*}
     h_c(\kappa,\rho):=\frac{\varepsilon_c+s_\rho}{2-\varepsilon_c-s_\rho}.
\end{equation*}
By the monotonicity of $G$, the stationary solution is spectrally stable for $0<s\leq s_\rho$ and spectrally unstable for $s_\rho<s\leq s_1$. Combining this with the stability for $0<\varepsilon\leq\varepsilon_c$ and noting that $h=\varepsilon/(2-\varepsilon)$ is strictly increasing, we conclude that $h_c(\kappa,\rho)$ is the first instability threshold.

Finally, by the Taylor expansion of $G^{-1}$ at zero, we have
\begin{equation*}
     s_\rho=\frac{\rho^2}{G'(0)}+O_\kappa(\rho^4)
    =-\frac{m_2z_c(2-\varepsilon_c)^2}{2}\rho^2+O_\kappa(\rho^4).
\end{equation*}
Thus,
\begin{equation*}
    h_c(\kappa,\rho)-h_c(\kappa)
    =\frac{2s_\rho}{(2-\varepsilon_c-s_\rho)(2-\varepsilon_c)}
    =-m_2z_c\rho^2+O_\kappa(\rho^4),
\end{equation*}
which completes the proof.
\end{proof}

\section*{Acknowledgments}
The present work is partially supported by the National Natural Science Foundation of China (Grant number: 12521001) and the Taishan Scholars Climbing Program of Shandong Province (Grant number: TSPD20240802).
We thank Alessandro Portaluri, Li Wu, and Alatancang Chen for their helpful discussions and valuable suggestions. We also used AI tools to assist with language editing, literature searches, and some mathematical arguments and
calculations. We take full responsibility for the content of this paper.

\bibliographystyle{plain}
\bibliography{refs}

\end{document}